\documentclass[aps,twocolumn,pra,superscriptaddress,10pt]{revtex4-2}

\usepackage[T1]{fontenc}
\usepackage{dsfont}
\usepackage{amsmath}
\usepackage{bm}
\usepackage{amssymb}
\usepackage{graphicx}
\usepackage{braket}
\usepackage{subfigure}
\usepackage{comment}
\usepackage[dvipsnames]{xcolor}
\newtheorem{proposition}{Proposition}

\usepackage{xcolor}

\usepackage[colorlinks=true,urlcolor=blue,citecolor=blue,linkcolor=blue]{hyperref}
\usepackage{float}	
\usepackage{enumitem}
\newcommand{\ie}{\hbox{\em i.e.{}}}
\newcommand{\eg}{\hbox{\em e.g.{}}}
\newcommand{\Un}{{\text{U}(n)}}
\def \Tr {\text{Tr}}

\makeatletter
\g@addto@macro\bfseries{\boldmath}
\makeatother

\newcommand{\rema}[1]{\textcolor{black}{#1}}

\newcommand{\snm}[1]{\Vert #1\Vert^{2}}

\begin{document} 
\title{Local-unitary averaging I: Optimal sensing in multipartite systems}

\author{Luis Arag\'on-Mu\~noz}
\email{luis.aragon@correo.nucleares.mx}
\affiliation{Instituto de Ciencias Nucleares\\ Universidad Nacional Autónoma de México PO Box 70-543, 04510, CDMX, México}
\author{Chryssomalis Chryssomalakos}
\email{chryss@nucleares.unam.mx}
\affiliation{Instituto de Ciencias Nucleares\\ Universidad Nacional Autónoma de México PO Box 70-543, 04510, CDMX, México}
\author{Ana Gabriela Flores-Delgado}
\email{ana.flores@correo.nucleares.unam.mx}
\affiliation{Instituto de Ciencias Nucleares\\ Universidad Nacional Autónoma de México PO Box 70-543, 04510, CDMX, México}
\author{John Martin}
\email{jmartin@uliege.be}
\affiliation{Institut de Physique Nucléaire, Atomique et de Spectroscopie, CESAM, University of Liège
\\
B-4000 Liège, Belgium}
\author{Eduardo Serrano-Ens\'astiga}
\email{edensastiga@izt.uam.mx}
\affiliation{Departamento de Física, Universidad Autónoma Metropolitana-Iztapalapa,
Av. Ferrocarril San Rafael Atlixco 186, C.P. 09310 Mexico City, Mexico}
\affiliation{Institut de Physique Nucléaire, Atomique et de Spectroscopie, CESAM, University of Liège
\\
B-4000 Liège, Belgium}
\date{\today}
\begin{abstract}
We consider the problem of identifying pure multipartite states $\rho$ that are optimal sensors of a given unitary transformation $Q$, in a suitably averaged sense. The criterion used is the minimization of the fidelity between the original state $\rho$ and the transformed one $Q \rho Q^\dagger$, averaged over the local-unitary (LU) orbit of $\rho$.  We extract from both $\rho$ and $Q$ a series of quadratic real-valued LU invariants and arrange them into vectors, called here schematically $r_\rho$, $r_Q$, respectively, whose (Euclidean) inner product is shown to provide the aforementioned average fidelity. Then, for a given transformation $Q$, the optimal sensors $\rho$ have invariant vectors $r_\rho$ with minimal ``height'' in the $r_Q$ direction.  
We apply this framework to bipartite qudits and to tripartite qubits and qutrits, obtaining a complete characterization in the bipartite case. We find that there is a particular class of transformations $Q$ that are equisensed by all probe states, and fully characterize them in the LU case.
\end{abstract}
\maketitle


\section{Introduction}
\label{Introduction}

Quantum metrology exploits genuinely quantum features to estimate parameters of experimentally realizable physical transformations with a precision beyond the fundamental limits of classical measurement devices~\cite{Toth_2014,RevModPhys.90.035005,doi:10.2514/1.J062707,PhysRevLett.132.190001}. In this context, the design of measurement protocols requires, among other aspects, the appropriate choice of quantum states or families of quantum states as probes, seeking those that exhibit greater sensitivity to a given transformation~\cite{Toth_2014,RevModPhys.90.035005}. On the other hand, in the presence of an undesired external interaction that could compromise the measurements in an experiment, it may be advantageous to select optimal states for sensing that are simultaneously less susceptible to such perturbations~\cite{PhysRevA.91.052310,Koczor_2020,9635793}.

In particular, multipartite systems provide a natural platform for distributed sensing, in which different parts of a probe may be spatially separated and used jointly to estimate distributed physical parameters~\cite{zhang2021distributed}. Such protocols have been experimentally implemented with entangled quantum states, both in atomic sensor networks~\cite{Malia2022} and with spatially separated photons~\cite{zhao2021field}. 
Spatial separation of the probe subsystems does not restrict the transformations they can undergo to products of local unitaries. Indeed, quantum networks can implement entangling gates between remote subsystems by combining shared entanglement with local operations and classical communication~\cite{Main2025,Xiao:Liu:Hu:Xiao:24}. This motivates considering general joint unitary transformations of distributed probes.

In this work, we ask which multipartite quantum probes are optimal for sensing a given transformation, and what aspects of their response remain independent of their local realization. This question is motivated by experimental settings in which local-unitary variations may arise either unintentionally, for instance through imperfections in state preparation and measurement~\cite{Sun2020}, or as part of a controlled protocol in which independent local-unitary transformations are deliberately randomized~\cite{Notarnicola2023}. It is also relevant in the case where the local realizations of different nodes may vary or their relative orientations may not be fixed or accessible, so that a shared reference frame is not available~\cite{Xu2026}. We therefore consider the average fidelity, over local-unitary orbits, between a state and its transformed state, and develop a characterization valid for any number of parties and subsystem dimensions.

The resulting framework provides a geometric description of the sensing problem. The average fidelity can be expressed as a Euclidean inner product between two real vectors, one associated with the probe and the other with the transformation. The vector associated with the probe belongs to a geometric locus embedded in a $(2^{k-1}-1)$-dimensional real space, where $k$ is the number of parties, and is determined by the squared norms of its different reduced density matrices. In this representation, the dependence on the probe is encoded in the allowed geometric locus, while the dependence on the transformation is encoded in a vector associated with the unitary. Thus, the search for optimal probes becomes a simple geometric problem over the locus, namely, to identify its ``lowest'' point, when the ``upwards'' direction is that of the vector of the transformation. This geometric viewpoint extends the analysis developed for single-spin sensors in~\cite{AragonMunoz2026} to multipartite systems with arbitrary local dimension.

Our approach is related to previous studies of the fidelity between bipartite states under LU transformations~\cite{ZhangCB15} and, more recently, to the analysis of bipartite channel fidelity averaged over orbits of LU transformations with fixed Schmidt coefficients~\cite{Rudzinski2026}. Beyond these results, the present characterization allows us to obtain a complete description of the bipartite case of qudits and to characterize the reduced-state purities that determine optimal sensing in three-qubit and three-qutrit systems. 
It also reveals a class of transformations that are \emph{equisensed}: although their sensing response may depend on the initial state, the fidelity averaged over its LU orbit is the same for every pure probe state, so entanglement offers no advantage under this sensing criterion. The geometric construction developed here also provides the basis for the analysis presented in the companion article~\cite{related_paper_2}, where its consequences for average gate fidelity, general quantum channels, and notions related to \emph{entangling power} are studied.

This article is organized as follows: in Sec.~\ref{sec:physical-motivation}, we formulate the problem, and in Sec.~\ref{sec:MathPre} we give a brief description of the mathematical and physical tools used throughout the work. In Sec.~\ref{sec:Omsaut}, we obtain the main result of the work, expressing the average fidelity over LU orbits as a Euclidean inner product between two real vectors. In Sec.~\ref{sec:sub_Bck2}, we completely characterize the bipartite case ($k=2$) for arbitrary qudits, while in Sec.~\ref{sec:tri} we explicitly study the cases of three qubits and three qutrits. Then, in Sec.~\ref{sec:equi}, we study \emph{equisensing} transformations and obtain a complete characterization in the general bipartite case, as well as a characterization of LU transformations exhibiting this property for $k\geq3$. Finally, the conclusions are presented in Sec.~\ref{sec:Conclusions}.

\section{Sensing unitary transformations in multipartite systems}
\label{sec:physical-motivation}

Suppose a source distributes a known pure $k$-partite quantum state among $k$ observers. The state, used as a probe, either remains unchanged or undergoes a specified unitary transformation $Q$, generated, for instance, by external fields, interactions between subsystems, or coherent control operations. The transformation  may be arbitrarily strong and need not be local. Which state best enables the observers to detect whether $Q$ occurred? To answer this question we consider that the subsystem held by each observer is an $n$-level qudit, and $\rho=|\psi\rangle\langle\psi|$ represents the joint pure probe. We quantify its response to $Q$ through the fidelity between the initial and transformed states,
\begin{equation}
    F_{\rho}(Q)
    \equiv
    \Tr\left(\rho Q\rho Q^{\dagger}\right)
    =
    \left|\bra{\psi}Q\ket{\psi}\right|^{2}.
\end{equation}
This fidelity is the transition probability between $\ket{\psi}$ and $Q\ket{\psi}$, represented by the density operators $\rho$ and $Q\rho Q^\dagger$. Smaller values indicate a stronger response to the transformation.

In practice, however, the same probe may admit different local realizations. Before the transformation $Q$ is applied, each observer may independently act on their subsystem with a LU $U_{i}$. These operations change the realization of the probe without changing its LU orbit. We therefore do not wish to privilege a particular choice of local realization. Writing $U=\bigotimes_{i=1}^{k}U_{i}\in\Un^{k}$ and $\rho_{U}=U\rho U^{\dagger}$, we average the fidelity over the LU orbit:
\begin{equation}
\label{PrhoQ}
\bar{F}_{[\rho]}(Q)
=
\int_{\Un^{k}}d\mu(U)\,
\Tr\left(
\rho_UQ\rho_UQ^\dagger
\right)\, ,
\end{equation}
where $d\mu(U)=\prod_{i=1}^{k}d\mu_{H}(U_i)$ is the product of the normalized Haar measures $d\mu_{H}$ on $\Un$. The label $[\rho]$ denotes the LU orbit of $\rho$, namely, the set of states obtainable from $\rho$ by LU transformations. For qubits, each $U_i$ corresponds to a Bloch-sphere rotation with three independent parameters; for qudits with higher local dimension, full $\Un$ control involves $n^2-1$ parameters, excluding an irrelevant global phase in both cases.

The quantity $\bar{F}_{[\rho]}(Q)$ is unchanged under LU conjugation of either the probe or the transformation. Thus, the averaged response depends only on the corresponding LU equivalence classes, \ie, $\bar{F}_{[\rho]}(Q)=\bar{F}_{\rho}([Q])=\bar{F}_{[\rho]}([Q])$.

The average in Eq.~(\ref{PrhoQ}) also has an operational interpretation. An explicit measurement of the overlap for a fixed $U$ uses two independently prepared copies of $\rho$. Each party applies the same sampled $U_{i}$ to its subsystem in both copies; $Q$ then acts on one copy while the other remains unchanged. Each observer measures the swap observable on their local pair, obtaining $s_{i}=\pm1$. For qubits, this is a singlet ($-1$) versus triplet ($+1$) measurement. After each run, they communicate their outcomes and record the product $s_{1}\cdots s_{k}$. Its average over repeated runs of the experiment estimates $F_{\rho_{U}}(Q)$ when $U$ is fixed~\cite{Ekert2002,Alves2003}. If, instead, each $U_i$ is sampled independently from the Haar measure in every run, the average of the recorded products estimates $\bar F_{[\rho]}(Q)$. This measurement protocol uses only local operations and classical communication (LOCC) between observers, although each observer must jointly measure the two subsystems held in their laboratory, one from each copy.

In single-copy discrimination, by contrast, the recorded $U$ is shared with the observers. They determine whether the probe remains in $\rho_{U}$ or has been transformed into $Q\rho_{U}Q^\dagger$. With equal priors, the optimal success probability is $\frac{1}{2}[1+\sqrt{1-F_{\rho_{U}}(Q)}]$, attainable by LOCC~\cite{Hayashi2008}. Any initial entanglement is supplied by the source during preparation of the probe as LOCC cannot create it from separable states. A smaller overlap $F_{\rho_{U}}(Q)$ therefore increases the optimal probability of correctly discriminating between these two possibilities. Here, we adopt the average overlap as our sensing criterion.

Does entanglement constitute a useful resource for detecting $Q$ according to this criterion? To address this question, consider a pure two-qubit probe with concurrence $C$. For the Pauli operator $X$, we will show that local averaging gives
\begin{equation}
  \begin{aligned}
    \bar{F}_{[\rho]}(X\otimes I)
    =
    \frac{1-C^{2}}{3}\, ,\quad
    \bar{F}_{[\rho]}(X\otimes X)
    =
    \frac{1+2C^{2}}{9}\, .
  \end{aligned}
  \label{eq:physical-motivation-qubit-example}
\end{equation}
Maximal entanglement minimizes the first overlap and maximizes the second. Thus, entanglement alone does not define a meaningful hierarchy of probes: its usefulness depends on the transformation one aims to detect.
If the goal is instead to protect the state against the same transformation, the preference is reversed. This contrast suggests that the relevant property of the probe is not its entanglement, but rather the response of its reduced states to averaging over LU transformations. Although an entangled probe may be globally pure, its subsystems generally appear mixed. This mixedness is quantified by the reduced-state purities, which are invariant under local unitaries. For two qubits, for example, the reduced purity is given by $p=\Tr(\rho_{A}^{2})=1-C^{2}/2$, decreasing from $1$ for product states to $\frac{1}{2}$ for maximally entangled states.

Our key result is that the purities of the reduced states suffice to predict the averaged response to any $Q$. Collecting them in a vector $p$, we find
\begin{equation}
  \bar F_{[\rho]}(Q)
  =
  t_Q\cdot p + \tau_Q
  \label{eq:physical-motivation-geometry}
\end{equation}
where $\cdot$ denotes the Euclidean inner product. The probe enters only through $p$, whereas the transformation enters the averaged response only through the coefficient vector $t_Q$ and the offset $\tau_Q$. Different multipartite states can therefore have the same averaged response, to all transformations, even when they are not related by local unitaries, namely whenever their reduced-state purities coincide.

Finding an optimal probe therefore amounts to minimizing $t_Q\cdot p$ over the locus of physically allowed purity vectors. The transformation $Q$ determines the weights $t_Q$, while the locus depends only on the multipartite system. This provides a universal geometric description of sensing: the same locus applies to every transformation, although different transformations may select different optimal probes.

Our criterion for detecting finite transformations connects to parameter estimation when the transformation approaches the identity. Specifically, for $Q_{\theta}=e^{-i\theta H}$, with $\hbar=1$, the limit $\theta\to0$ gives
\begin{equation}
  1-\bar{F}_{[\rho]}(Q_{\theta})
  =
  \frac{\theta^2}{4}\int_{\Un^{k}} d\mu(U)\,
  \mathcal{F}_{\mathrm Q}(\rho_{U},H)+O(\theta^{4})\, ,
  \label{eq:physical-motivation-qfi}
\end{equation}
where $\mathcal F_{\mathrm Q}(\rho_U,H)=4\operatorname{Var}_{\rho_U}(H)$ is the pure-state quantum Fisher information~\cite{BraunsteinCaves1994}. Thus, minimizing the averaged overlap for sufficiently small $\theta$ amounts, to leading order, to maximizing the averaged quantum Fisher information for estimating $\theta$. For pure probes, the skew information equals the variance, so when $H$ acts on a single subsystem this connects directly with metrology based on the average skew information~\cite{Farace2016}.

For pure bipartite probes, discriminating strength quantifies the guaranteed ability to distinguish an unchanged probe from one subjected to a LU, by considering the least detectable unitary within a family with a fixed nondegenerate spectrum~\cite{Farace2014}. Our approach instead evaluates the response to a specified finite transformation, which may be nonlocal, by averaging over LU realizations of the multipartite probe.

This averaging over local realizations also connects our approach with studies of multipartite qubit transfer~\cite{Apollaro2023} and bipartite channel fidelity, where affine dependence on reduced-state purity has been established for arbitrary channels with equal local dimensions~\cite{Rudzinski2026}. Our framework extends the fidelity-based viewpoint of single-spin (\ie, single-qudit) metrology~\cite{AragonMunoz2026} to the sensing of finite transformations in multipartite systems. 
\section{Mathematical Preliminaries}
\label{sec:MathPre}
\subsection{Background and notation}
\label{Ban}
Throughout this work, we consider pure states $|\psi\rangle$ of a system of $k$ qudits, each with $n$ levels. The corresponding Hilbert space is $\mathcal{H}=(\mathcal{H}_n)^{\otimes k}$, where $\mathcal{H}_n\cong\mathbb{C}^n$ and we write the associated density operator $\rho=|\psi\rangle\langle\psi|$. We allow for general unitary transformations $Q\in\mathrm{U}(n^k)$ acting on the full Hilbert space $\mathcal{H}$, including nonlocal transformations.

In what follows, it will often prove convenient to vectorize an $m \times m$ matrix, $A \rightarrow \ket{A}$, where the $m^{2}$ components of $A$ are arranged sequentially in the vector $\ket{A}$, \eg, $\ket{A}=(a,b,c,d)^T$ for $A=(\begin{smallmatrix} a&b\\c&d\end{smallmatrix})$, \ie, $\ket{A}_{(ij)}=A_{ij}$, where $(ij)$ is a composite index ranging over the $m^2$ values $\{11,12,\ldots,1m,21,\ldots,mm\}$ (we omit the parentheses from now on). Then, 
\begin{equation}
    \label{vecprod}
    \ket{UAW^\dagger}
    =
    (U \otimes \bar{W}) \ket{A}
    \, ,
\end{equation}
where $\bar{W}$ is the complex conjugate of $W$, $W^\dagger=\bar{W}^T$, and $(A \otimes B)_{ij \, kl}=A_{ik} B_{jl}$. In this notation, the Hilbert-Schmidt inner product is given by
\begin{equation} \label{metricun}
g(X,Y) = \Tr(X^{\dagger} Y)=\langle X|Y\rangle \, ,
\end{equation}
and we denote the Hilbert-Schmidt norm by
\begin{equation}
\Vert A\Vert = \sqrt{g(A,A)} = \sqrt{\langle A|A\rangle}\, .
\end{equation}
\subsection{A subspace of invariant operators}
\label{TsoSU2io}
$\text{U}(n)$ acts by conjugation on $A\in M_{n^2}(\mathbb{C})$ as follows 
\begin{equation}
    A\mapsto (U\otimes U)A(U^\dagger\otimes U^\dagger).
\end{equation}
Using the vectorization identity above, we can write this as
\begin{equation}
\ket{A}\mapsto\mathbb{U}\ket{A},
\qquad
\mathbb{U}=U\otimes U\otimes\bar U\otimes\bar U.
\end{equation}
Note that matrices of the form $U \otimes U$ form a subgroup $K$ of $\text{U}(n) \times \text{U}(n)$. The subspace $I^K$ of matrices in $M_{n^2}(\mathbb{C})$ invariant under conjugation by $K$ is 2-dimensional --- a basis $\mathcal{E}=\{\mathcal{E}_0,\mathcal{E}_1\}^T$ in $I^K$ is given by the $n^2$-dimensional identity matrix $I =\mathcal{E}_0$ and the swap matrix $F=\mathcal{E}_1$, with
\begin{equation}
    \label{In2Fdef}
    I_{ij \, kl}=\delta_{ik}\delta_{jl}
    \, ,
    \quad 
    F_{ij \, kl}= \delta_{il} \delta_{jk}
    \, .
\end{equation}
Since $\snm{I}=\snm{F}=n^{2}$ and 
$\braket{I |F}=n$, an orthonormal basis 
$\tilde{\mathcal{E}}=\{ \tilde{\mathcal{E}}_0, \tilde{\mathcal{E}}_1 \}^T$ in $I^K$, and the associated projector, are given by 
\begin{equation}
\tilde{\mathcal{E}}_0=\frac{I}{n}
\, ,
\quad 
\tilde{\mathcal{E}_1}=\frac{F-I/n}{\sqrt{n^2-1}}
\, ,
\quad
\Lambda=\sum_{i=0}^{1}\ket{\tilde{\mathcal{E}}_i}\bra{\tilde{\mathcal{E}}_i}
\, .
     \label{Lambdadef}
\end{equation}
The transformation matrix $M$ that connects the two bases, $\tilde{\mathcal{E}}=M \mathcal{E}$, is given by
\begin{equation}
    M
    =
    \displaystyle\frac{1}{n \sqrt{n^{2}-1}}\left(\begin{array}{cc}
    \sqrt{n^{2}-1}&0\\
    -1&n
    \end{array}\right)\, .
    \label{eq:transf_matrix_M}
\end{equation}
%
\section{Optimal multipartite sensors for arbitrary unitary transformations}
\label{sec:Omsaut}
\subsection{A general formula for the average fidelity}
We obtain here a simple general formula for the $\Un^{k}$-average fidelity of a finite unitary transformation $Q$, valid for any number of parties $k$. Indeed, using successive vectorizations freely in Eq.~(\ref{PrhoQ}), we compute
\begin{align}
    \bar{F}_{[\rho]}(Q)
    &=
    \int_{\Un^{k}} d\mu \bra{\rho_U} Q \otimes \bar{Q} \ket{\rho_U}
    \nonumber
    \\
    &=
    \int_{\Un^{k}} d\mu \bra{\rho} \mathbb{U}^\dagger (Q \otimes \bar{Q}) \mathbb{U} \ket{\rho}
    \nonumber
    \\
    &=
    \int_{\Un^{k}} d\mu \Tr \left( 
    (Q \otimes \bar{Q}) \mathbb{U} \ket{\rho}\bra{\rho} \mathbb{U}^\dagger
    \right)
    \nonumber
    \\
    &=
    \bra{Q^\dagger \otimes Q^T} \int_{\Un^{k}} d\mu \, U \otimes \bar{U} \otimes \bar{U} \otimes U \ket{\ket{\rho}\bra{\rho}}
    \nonumber
    \\
    &=
    \bra{Q^\dagger \otimes Q} 
    \underbrace{
    \int_{\Un^{k}} d\mu \, U \otimes U \otimes \bar{U} \otimes \bar{U}
    }_{\mathbb{B}} \ket{\rho \otimes \rho}
    \, ,
    \label{PrhoQ2}
\end{align}
where we used \eqref{metricun} to pass from the third to the fourth line. The last step may be verified by expressing everything in terms of indices. For the integral $\mathbb{B}$ in Eq.~\eqref{PrhoQ2}, it is useful to introduce the permutation operator $\Pi$ acting on $\Un^{4k}$ that reorders the spaces as follows: 
\begin{eqnarray}
	\Pi:(1,\dots,4k)
	\mapsto&&(1,1+k,1+2k,1+3k,\\
	\nonumber
	&&2,2+k,2+2k,2+3k,\dots,k,2k,3k,4k)\, .
\end{eqnarray}
Each local Haar average produces the orthogonal projector $\Lambda$ of Eq.~(\ref{Lambdadef}) onto the corresponding invariant subspace~\cite{zhang2024,Mele2024}. Since the local unitaries are averaged independently, the full multipartite Haar average is
\begin{equation}
	\label{eq:mat_B}
	\mathbb{B}
	=
	\Pi^{\dagger}\Lambda^{\otimes k}\Pi\, .
\end{equation}
Returning to Eq.~(\ref{PrhoQ}), we use the $\tilde{r}$-vector representation introduced in Appendix~\ref{Ap:r_vector}. The $\Un^k$-average fidelity then takes the geometric form
\begin{equation}
	\label{eq:PrhoQ_2_b}
	\bar{F}_{[\rho]}(Q) 
    =
    G(\tilde{r}_{Q},\tilde{r}_{\rho})\, ,
\end{equation}
namely, it is given by the inner product of the vectors associated with $Q$ and $\rho$ with respect to the Riemannian metric
\begin{equation}
	\label{eq:metric_G}
	G
	=
	\displaystyle\frac{1}{n^{k}(n^{2}-1)^{k}}\left(\begin{array}{cc}
	n&-1\\
	-1&n	
	\end{array}\right)^{\otimes k}\, .
\end{equation}
For any $A\in M_{n^k}(\mathbb{C})$ and $i=1,\dots,2^k$, the vector $\tilde r_A$ is formed from the squared Hilbert--Schmidt norms of all reduced operators:
\begin{equation}
    \label{eq:purities_vec}
    (\tilde r_A)_i=\snm{A_{X(i)}},
    \quad
    A_{X(i)}\equiv\Tr_{X(i)}(A).
\end{equation}
Here, the index $i$ labels the $2^k$ subsets of $I_k=\{1,\dots,k\}$, where the integers specify the particle labels. Specifically, if $\sigma(m)\in\{0,1\}^k$ denotes the $k$-digit binary representation of $m$ (including leading zeros), then
\begin{equation}
    \label{eq:X_symbol}
    X(i)=\bigl\{j\in I_k:\sigma(i-1)_j=0\bigr\},
\end{equation}
where a digit $0$ indicates a traced subsystem and a digit $1$ a retained subsystem.
For $X(i)=\{x_1,\dots,x_{|X(i)|}\}$, the corresponding partial trace is
\begin{equation}
    \label{eq:tr_X}
    \Tr_{X(i)}
    =\Tr_{x_1}\circ\cdots\circ\Tr_{x_{|X(i)|}},
\end{equation}
with $\Tr_{\emptyset}(A)=A$.
For the formal details of the result in Eq.~(\ref{eq:PrhoQ_2_b}), see Appendix~\ref{Ap:r_vector}.

For example, for $k=2$, the binary strings $00,01,10,11$ correspond to tracing out both subsystems, the first, the second, or neither, respectively. Hence, the sets $X$ are given by $X(1)=\{1,2\}$, $X(2)=\{1\}$, $X(3)=\{2\}$ and $X(4)=\emptyset$. Therefore, the components of $\tilde{r}_A$ take the form
\[\begin{array}{ll}
	\bigl(\tilde{r}_{A}\bigr)_{1}
	&=
	\snm{A_{X(1)}}
	=
	\snm{A_{\{1,2\}}}
	=
	|\Tr(A)|^{2}\, ,\\
	\\
	\bigl(\tilde{r}_{A}\bigr)_{2}
	&=
	\snm{A_{X(2)}}
	=
	\snm{A_{\{1\}}}\, ,\\
	\\
	\bigl(\tilde{r}_{A}\bigr)_{3}
	&=
	\snm{A_{X(3)}}
	=
	\snm{A_{\{2\}}}\, ,\\
	\\
	\bigl(\tilde{r}_{A}\bigr)_{4}
	&=
    \snm{A_{X(4)}}
    =
    \snm{A_{\emptyset}}
    =
	\snm{A}\, .
\end{array}\]

For a pure $k$-partite state $\rho\in P(\mathcal{H})$, the components of $\tilde{r}_{\rho}$, given by Eq.~(\ref{eq:purities_vec}), reduce to purities of the different reduced density matrices, and the vector exhibits a palindromic symmetry, 
\begin{equation}
	\label{eq:palindromo}
	\bigl(\tilde{r}_{\rho}\bigr)_{i}
	=
	\bigl(\tilde{r}_{\rho}\bigr)_{2^{k}-i+1}
    \, ,
\end{equation}
which follows by applying the Schmidt decomposition to the bipartition
$X(i)|\overline{X}(i)$ of the pure state $\rho$~\cite{Nie.Chu:11}, \ie, $\snm{\rho_{X(i)}}=\snm{\rho_{\overline{X}(i)}}$, where $\overline{X}(i)$ denotes the complement of $X(i)$ in $I_k$. In this sense, a natural choice of basis is one that separates the vector space $\mathbb{R}^{2^k}$ into symmetric and antisymmetric sectors with respect to the pairs $(i,\bar{i})$, where $\bar{i}\equiv 2^{k}-i+1$. The change of basis results in the vector decomposition
\begin{equation}
    \tilde{r}_{A}
    =
    \tilde{r}_{A}^{-}\oplus \tilde{r}_{A}^{+}.
\end{equation}
Since $\tilde{r}^-_{\rho}=0$, only the symmetric part contributes to the optimization of $\bar{F}_{[\rho]}(Q)$, with components
\begin{eqnarray}
		(\tilde{r}_{A}^{+})_{\alpha}
		&=&
		\displaystyle\frac{(\tilde{r}_{A})_{2^{k-1}+1-\alpha}+(\tilde{r}_{A})_{2^{k-1}+\alpha}}{\sqrt{2}}\\
        \nonumber\\
        &=&
        \displaystyle\frac{\snm{A_{X(2^{k-1}+\alpha)}}+\snm{A_{\overline{X(2^{k-1}+\alpha)}}}}{\sqrt{2}}
        \, ,
        \label{eq:r_tilde_plus}
\end{eqnarray}
for $\alpha\in \{1,2,\dots,2^{k-1}\}$.

In the new basis, the $\Un^{k}$-average fidelity can be written in a more convenient way. 
\rema{Since $\snm{\rho_{\emptyset}}=\snm{\rho_{I_{k}}}=1$, we have
$\tilde{r}_{\rho}^{+}=\sqrt{2}\,(p\oplus1)$. Here, $p\in\mathbb{R}^{N}$, with
$N=2^{k-1}-1$, is the vector of reduced-density-matrix purities, defined by}
\begin{equation}
    p_{\alpha}
    =
    \snm{\rho_{X(2^{k-1}+\alpha)}}\quad \bigl(\alpha\in\{1,\dots,N\}\bigr)\, .
    \label{eq:purity_alpha}
\end{equation}
In this way, we can express (\ref{eq:PrhoQ_2_b}) in the form of (\ref{eq:physical-motivation-geometry}), \ie, as the sum of a Euclidean inner product and a term independent of $\rho$, where the pair $(t_{Q},\tau_{Q})$ corresponds to the decomposition
\begin{equation}
\sqrt{2}G_{+}\cdot \tilde{r}_{Q}^{+}
=
t_{Q}\oplus \tau_{Q}\, .
\label{eq:sep_t_tau}
\end{equation}
Here $G_{+}$ is the reduced metric with components given by
\begin{equation}
	\label{eq:g_plus}
	\bigl(G_{+}\bigr)_{\alpha \beta}
	=
	\frac{(-n)^{s_{\alpha \beta}}
    \left(
    n^{k-2s_{\alpha \beta}}+(-1)^k 
    \right)}{n^{k} (n^{2}-1)^{k}} 
    \, ,
\end{equation}
where $s_{\alpha \beta}$ denotes the Hamming distance between the binary strings $\sigma(\alpha-1)$ and $\sigma(\beta-1)$, \ie, the number of positions at which the corresponding entries of the binary strings $\sigma(\alpha-1)$ and $\sigma(\beta-1)$ differ.

\rema{We denote by $\mathcal{R}^{(k,n)}$ the locus of all $p$-vectors associated with pure states of $k$ qudits of $n$ levels --- its dimension is bounded by}:
\begin{equation}
	\label{eq:dim_locus}
	\textup{dim}\bigl(\mathcal{R}^{(k,n)}\bigr)
    \leq 
    N
    \, .
\end{equation}
For $k=2,3$, the locus $\mathcal{R}^{(k,n)}$ is determined entirely by single-particle purities. Its characterization therefore is related to the single-particle pure quantum marginal problem which asks which collections of reduced density matrices are compatible with a common global pure state~\cite{Klyachko2006}. To describe the single-particle marginal constraints, let $\{\rho_{(1)},\rho_{(2)},\dots,\rho_{(k)}\}$ be the single-particle reduced density matrices of a $k$-partite pure state, where $\rho_{(i)}=\operatorname{Tr}_{I_k\setminus\{i\}}(\rho)$, and let $\{\vec{\lambda}_1,\dots,\vec{\lambda}_k\}$ denote their eigenvalue vectors, with eigenvalues arranged in nonincreasing order. The set of all compatible tuples $\vec{\lambda}=(\vec{\lambda}_1,\dots,\vec{\lambda}_k)$ forms a convex polytope~\cite{christandl2014eigenvalue,macikazek2017quantum}.

For $k\ge4$, the determination of $\mathcal{R}^{(k,n)}$ becomes considerably more involved. In this case, the locus involves not only single-particle purities, but also on the purities of higher-order reduced density matrices. Its characterization therefore involves compatibility constraints for reduced density matrices on overlapping subsystems, that is, subsystems sharing one or more particles~\cite{yu2021complete}.

Before studying the bipartite and tripartite cases in detail, we point out the following reformulation of the result in Eq.~\eqref{eq:physical-motivation-geometry}:
\begin{equation}
\bar{F}_{[\rho]}(Q)
=
\frac{n^{k}+|\Tr(Q)|^{2}}{n^{k}(n^{k}+1)}
+t_{Q}\cdot(p-\langle p\rangle)\, ,
\label{eq:f_bar_2}
\end{equation}
where the first term is the average gate fidelity of $Q$ relative to the identity, obtained by averaging over all pure states in the projective space of the full Hilbert space with respect to the normalized Fubini-Study (FS) measure~\cite{nielsen2002simple}; see also the companion article~\cite{related_paper_2} for technical details. The vector $\langle p\rangle$ contains the corresponding mean reduced purities, given by Lubkin's formula~\cite{lubkin1978entropy}:
\begin{equation}
\langle p\rangle_{\alpha}
=
\frac{n^{|X(2^{k-1}+\alpha)|}+n^{k-|X(2^{k-1}+\alpha)|}}{n^{k}+1}\, .
\label{eq:lubkin_2_1}
\end{equation}
Geometrically, $\langle p\rangle$ is the barycentre of the distribution on $\mathcal{R}^{(k,n)}$ generated by FS-random pure states. The only dependence of the right hand side of Eq.~(\ref{eq:f_bar_2}) on the probe state is via the $t_{Q}\cdot(p-\langle p\rangle)$ term, hence, the detection performance is determined by how the purity vector $p$ is displaced from its FS mean $\langle p\rangle$ in the direction specified by $t_Q$.

As an illustration of Eq.~\eqref{eq:f_bar_2}, consider a transformation that acts non-trivially on a single subsystem. This case is of particular interest because it illustrates how detection optimization can be achieved without necessarily requiring genuine multipartite entanglement. If $Q=V_a$ acts as $V$ on subsystem $a$ and as the identity on the remaining $k-1$ subsystems, then for any $k\geq2$,
\begin{equation}\label{eq:single_party_unitary}
\bar F_{[\rho]}(Q)
=\frac{|\Tr(V)|^2}{n^2}
+\frac{n^2-|\Tr(V)|^2}{n(n^2-1)}
\left(p_a-\frac1n\right).
\end{equation}
Unless $V=e^{i\phi}I$, optimal pure probes satisfy $p_a=1/n$ and are therefore maximally entangled across the bipartition $a|\bar a$, where $\bar{a}$ denotes the complement of subsystem $a$ (made of the remaining $k-1$ qudits). For three parties, the optimality condition is satisfied not only by states with $p_1=p_2=p_3=1/n$, but also by states with $p_a=1/n$ and arbitrary admissible values of the other purities. Thus, a maximally entangled pair involving subsystem $a$, tensored with a pure state of the remaining party, already attains the optimum.
\section{Bipartite case}
\label{sec:bipartite_case}
\label{sec:sub_Bck2}	
For bipartite pure states ($k=2$), the two subsystems have the same reduced purity $p$, which is the only probe-dependent parameter entering the averaged fidelity. The one-dimensional vector $t_{Q}$ and the scalar $\tau_{Q}$ are in this case given by 
\begin{eqnarray}
\label{eq:tQBipartite}
t_{Q}
&=&
\displaystyle\frac{nc(\Vert Q_{\{1\}}\Vert^{2}+\Vert Q_{\{2\}}\Vert^{2})-n^{2}-|\Tr(Q)|^{2}}{2n^{5}(1-c)^{2}}\, ,\\
\nonumber\\
\label{eq:tauQBipartite}
\tau_{Q}
&=&
\displaystyle\frac{nc(n^{2}+|\Tr(Q)|^{2})-\snm{Q_{\{1\}}}-\snm{Q_{\{2\}}}}{2n^{5}(1-c)^{2}}\, ,
\end{eqnarray}
where $c=\frac{n^{2}+1}{2n^{2}}$. 

The one-dimensional locus $\mathcal{R}^{(2,n)}$ is a line segment parametrized by the purity $p\in[1/n,1]$, with maximally entangled and separable states located at opposite endpoints. Therefore, the choice of the optimal sensor depends only on the sign of $t_{Q}$. To characterize $Q$ according to the direction of $t_Q$, it is useful to introduce the normalized variables
\begin{equation}
x
=
\displaystyle\frac{\snm{Q_{\{1\}}}}{n^{3}}\, ,\quad
y
=
\displaystyle\frac{\snm{Q_{\{2\}}}}{n^{3}}\, ,\quad
z
=
\displaystyle\frac{|\Tr(Q)|^{2}}{n^{4}}\, ,
\end{equation}
in terms of which the vector $t_{Q}$ can be expressed as
\begin{equation}
t_{Q}
=
\displaystyle\frac{1}{2n(1-c)^{2}}\left[c\left(x+y-\frac{1}{n^{2}c}\right)-z\right]\, .
\label{eq:t_Q_non_local}
\end{equation}
Since $Q\in\mathrm{U}(n^2)$, $\snm{Q}=n^2$ and Cauchy--Schwarz gives $\snm{Q_{\{i\}}}\leq n^3$ and $|\Tr(Q)|\leq n^2$. Thus $(x,y,z)\in[0,1]^3$. More precisely, the set of attainable $(x,y,z)$ is contained in the $3$-simplex
\begin{equation}
\label{eq:dom_x_y_z}
\mathcal D
=
\bigl\{(x,y,z)\in[0,1]^3:
x+y-z\leq1,\ z\leq x,\ z\leq y\bigr\},
\end{equation}
whose vertices are $(0,0,0)$, $(1,0,0)$, $(0,1,0)$, and $(1,1,1)$. To establish these constraints, choose a Hilbert--Schmidt orthonormal operator basis $\{E_\alpha\}_{\alpha=0}^{n^2-1}$ of $M_n(\mathbb C)$ with $E_0=I/\sqrt n$, so that $E_{\alpha>0}$ are traceless. Expanding $Q=\sum_{\alpha,\beta}q_{\alpha\beta}E_\alpha\otimes E_\beta$ gives
\begin{equation}
Q_{\{1\}}=\sqrt n\sum_\beta q_{0\beta}E_\beta,
\qquad
Q_{\{2\}}=\sqrt n\sum_\alpha q_{\alpha0}E_\alpha,
\end{equation}
and hence
\begin{equation}
x=\frac{1}{n^2}\sum_\beta|q_{0\beta}|^2,\qquad
y=\frac{1}{n^2}\sum_\alpha|q_{\alpha0}|^2,\qquad
z=\frac{|q_{00}|^2}{n^2}.
\end{equation}
These expressions imply $z\leq x,y$, while $\snm{Q}=n^2$ yields
\begin{equation}
1=x+y-z+\frac{1}{n^2}
\sum_{\alpha,\beta=1}^{n^2-1}|q_{\alpha\beta}|^2,
\end{equation}
which proves $x+y-z\leq1$. Equality holds precisely when all $q_{\alpha\beta}$ with $\alpha,\beta>0$ vanish. Thus, the face $z=x+y-1$ contains exactly the unitary transformations of the form $Q=\frac{\Tr(Q)}{n^2}I\otimes I+I\otimes A+B\otimes I$, where $A$ and $B$ are traceless.

Equation~\eqref{eq:t_Q_non_local} shows that $t_Q=0$ on the plane
\begin{equation}
\label{eq:plane_pi_2}
z=c(x+y)-\frac{1}{n^2}.
\end{equation}
This plane separates $\mathcal D$ into two regions. Above it (taking $z$ vertical), $t_Q<0$ and separable pure states are the optimal sensors; below it, $t_Q>0$ and maximally entangled states are optimal. For transformations $Q$ whose triples $(x,y,z)$ lie on the plane, all pure bipartite probes have the same average fidelity. 

\begin{figure}[hbt]
\centering
\includegraphics[width=\linewidth]{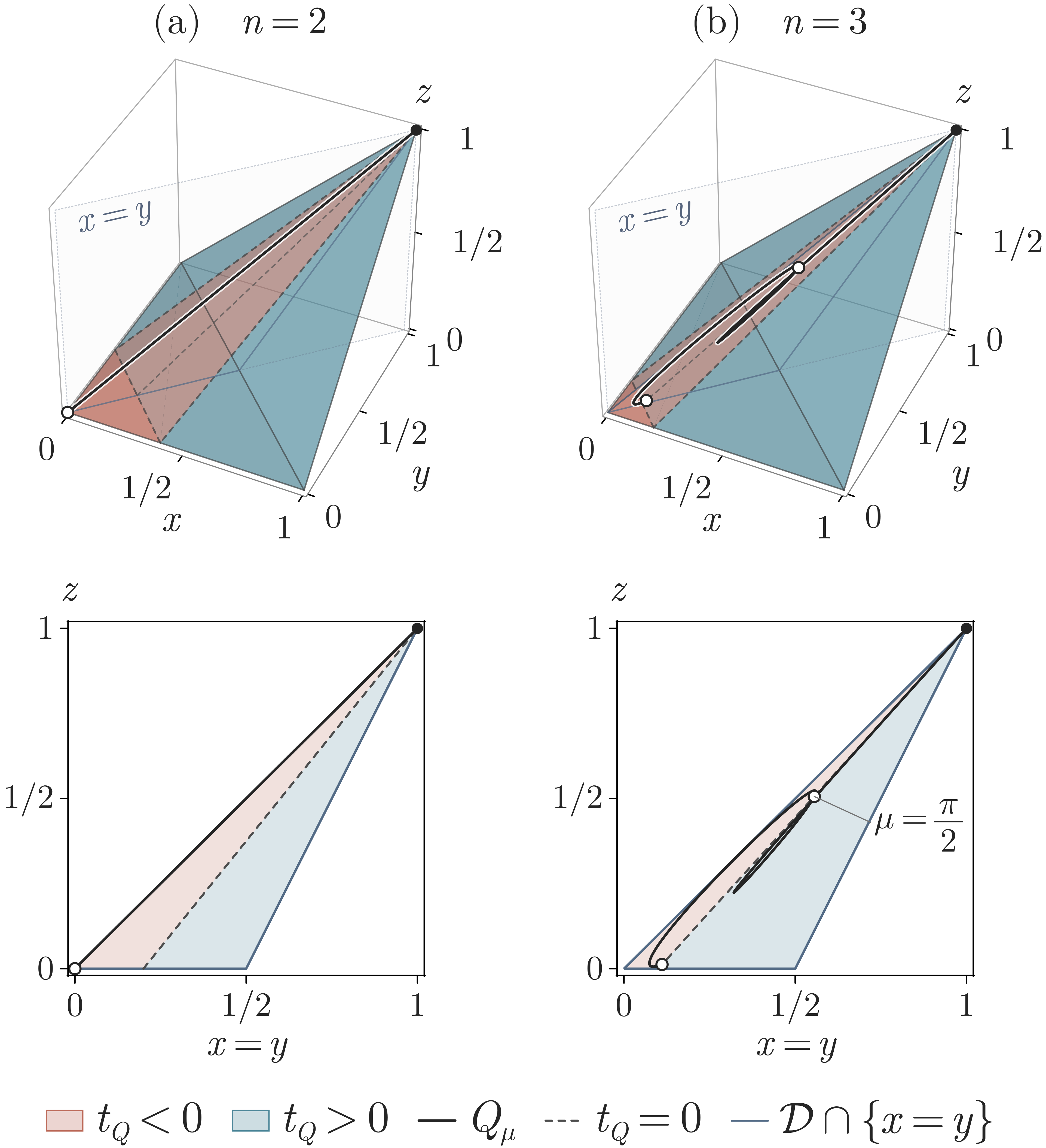}
\caption{Geometric representation of the squeezing transformation $Q_\mu=e^{-i\mu J_z^2}$ for two qudits with (a) $n=2$ and (b) $n=3$. The black curve traces $(x(\mu),y(\mu),z(\mu))$ as $\mu$ varies. The upper panels show the enclosing simplex $\mathcal D$, while the lower panels show its section by the plane $x=y$, which contains the curve. Red-brown and teal-blue indicate the regions $t_Q<0$ and $t_Q>0$, where separable and maximally entangled pure probes, respectively, minimize the averaged fidelity. The boundary between these regions satisfies $t_Q=0$, where all pure probes have the same average fidelity.}
\label{fig:bi_nonloc_uni}
\end{figure}

As an example, consider the squeezing transformation $Q_\mu=e^{-i\mu J_z^2}$, where
$J_z=S_z\otimes I+I\otimes S_z$ is the total spin component along $\hat{z}$ and $S_z$ is the corresponding single-particle spin-$s$ operator (with $s=\frac{n-1}{2}$). $Q_\mu$ cannot be expressed as a product of local unitaries, except when $\mu\in\pi\mathbb Z$. We find
\begin{eqnarray}
n=2:\quad t_{Q_{\mu}}
&=&
-\displaystyle\frac{4}{9}\sin^{2}\left(\frac{\mu}{2}\right)\, ,\\
\nonumber\\
n=3:\quad t_{Q_{\mu}}
&=&
\displaystyle\frac{2}{9}\cos(\mu)\sin^{2}\left(\displaystyle\frac{\mu}{2}\right)\sin^{2}(\mu)
\, .
\end{eqnarray}
In the 2-qubit case ($n=2$) $t_{Q_{\mu}}<0$ for $\mu\in(0,2\pi)$, indicating that this transformation is better detected by separable states. For $n=3$, $t_{Q_{\mu}}>0$  for $\mu\in(0,\frac{\pi}{2}) \cup (\frac{3\pi}{2},2\pi)$, while $t_{Q_{\mu}}<0$ for $\mu\in(\frac{\pi}{2},\pi) \cup (\pi,\frac{3\pi}{2})$. Figure~\ref{fig:bi_nonloc_uni} shows how this behavior is reflected in the curve $\mu\mapsto \bigl(x(\mu),y(\mu),z(\mu)\bigr)$, which is contained in the plane $x=y$ because $Q_\mu$ is invariant under exchange of the two qutrits.

For a LU transformation $Q=U_{1}\otimes U_{2}$, $\Tr(Q)=\Tr(U_{1})\Tr(U_{2})$ holds and, consequently, the allowed domain for $(x,y,z)$ in $\mathcal{D}$ is reduced to its intersection with the hyperbolic paraboloid $z=x\,y$. In particular, the intersection of the aforementioned paraboloid with the plane where $t_{Q}=0$ gives rise to a curve, whose projection on the $(x,y)$-plane is a hyperbola centered at $(c,c)$ with asymptotes $x,y=c$:
\begin{equation}
    \label{eq:hyp_u_v}
     (x-c)(y-c)
    =
    (1-c)^{2}\, .
\end{equation}
Thus, this hyperbola divides the square $[0,1]^{2}$ into two regions; the region between the branches characterizes the bipartite LU transformations for which $t_{Q}>0$, while the transformations that fall in the region below the left branch (where $0 \leq x \leq 2/(n^2+1)$) satisfy $t_{Q}<0$.
As for the right branch ($c<x$, $c<y$), only the point $(1,1)$ is allowed in the domain $[0,1]^{2}$. Indeed, since $x-c\leq 1-c$ and $y-c\leq 1-c$, one has $(x-c)(y-c)\leq(1-c)^{2}$, 
with equality only for $x=y=1$, which describes the one-parameter family
\begin{equation}
    \label{eq:right_branch}
    Q
    =
    U_{1}\otimes U_{2}
    =
    e^{i\phi} I\otimes I\, ,\qquad \phi\in[0,2\pi)\, .
\end{equation}

\begin{figure}[hbt]
\centering
\includegraphics[width=0.8\linewidth]{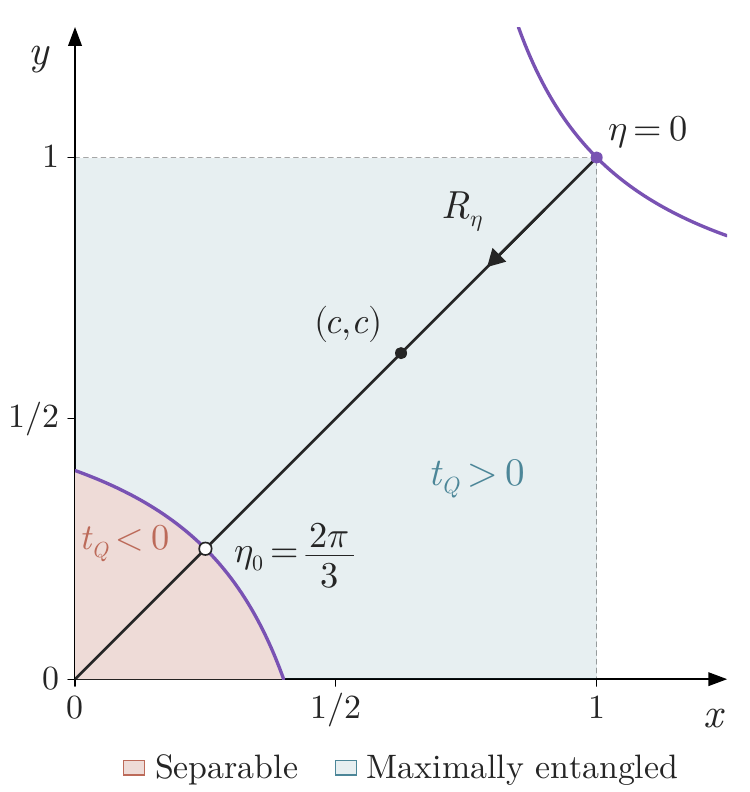}
\caption{Hyperbola (in violet) of Eq.~(\ref{eq:hyp_u_v}) and $R_{\eta}$ (in black) for $n=2$. The region $t_{Q}<0$, where the optimal sensors are separable states, is shown in red-brown and $t_{Q}>0$, where the optimal sensors are the maximally entangled states, in teal-blue.}
\label{fig:bi_loc_uni}
\end{figure}

As an illustrative example, consider the rigid rotation $R_{\eta}=e^{-i\eta J_{z}}$. This is a LU transformation, for $U_{1}=U_{2}=e^{-i\eta S_{z}}$. Consequently, $R_{\eta}$ projects  onto the diagonal segment $\eta\mapsto \frac{\chi^{2}_{n}(\eta)}{n^{2}}(1,1)$ in the $x$-$y$ plane, where $\chi_{n}(\eta)$ is the SU(2) character of the $n$-dimensional irreducible representation, given by
\begin{equation}
\label{eq:char_s_irrep}
\chi_{n}(\eta)
=
\displaystyle\frac{\sin\big(\frac{n\eta}{2}\big)}{\sin(\frac{\eta}{2})}\, .
\end{equation}
This curve starts, for $\eta=0$, at $(1,1)$ and intersects the left branch of the hyperbola whenever $|\chi_n(\eta)|=1$. Let $\eta_0$ denote the first positive solution of this equation. For example, for $n=2$ one finds $\eta_0=\frac{2\pi}{3}$, as shown in Fig.~\ref{fig:bi_loc_uni}. For odd $n$, additional intersections may occur at points where $\chi_n(\eta)=-1$; for instance, when $n=3$, the point $\eta=\pi$ is also a crossing.

\section{Tripartite case} 
\label{sec:tri}
For tripartite pure states ($k=3$), each two-particle reduction has the same purity as the complementary single-particle reduction, so the averaged fidelity depends on only three reduced purities. The corresponding vector $t_Q$ and scalar $\tau_Q$ are given by
\begin{eqnarray}
\label{eq:tQtripartite}
    (t_{Q})_{i}
    &=&
    a\Bigl[\snm{Q_{\{i\}}}+\snm{Q_{\overline{\{i\}}}}-b \displaystyle\sum\limits_{X\subseteq I_{3}}\snm{Q_{X}}\Bigr]\, ,\\
    \nonumber\\
    \label{eq:tauQtripartite}
    \tau_{Q}
    &=&
    a\Bigl[n^{3}+|\Tr(Q)|^{2}-b \sum_{X\subseteq I_{3}}\snm{Q_{X}}\Bigr]\, ,
\end{eqnarray}
where $a=\frac{1}{n^{3}(n+1)(n-1)^{2}}$ and $b=\frac{n}{(1+n)^{2}}$.
Thus, both $t_{Q}$ and $p$ are, in this case, three-dimensional vectors, and the locus $\mathcal{R}^{(3,n)}\subset \mathbb{R}^{3}$ is more complicated than the bipartite segment $\mathcal{R}^{(2,n)}\subset \mathbb{R}$.
 This is illustrated in the following subsections, where we consider the cases of three qubits and three qutrits, for which $\mathcal{R}^{(3,2)}$ and $\mathcal{R}^{(3,3)}$ exhibit distinct shapes.
 
Despite this $n$-dependence, a common geometric structure emerges. First, $\mathcal{R}^{(3,n)}$ is invariant under permutations of the three subsystems, which act on the locus as appropriate reflections, or rotations by $2\pi/3$ about the diagonal axis $p_1=p_2=p_3$. The segment $\ell_{\textup{Diag}}$ on this axis joins the vertices
\begin{equation}
e_{0}=\frac{1}{n}(1,1,1),
\qquad
e_{4}=(1,1,1),
\label{e04def}
\end{equation}
corresponding to maximally mixed single-particle reductions and fully separable states, respectively.
The points on this segment admit totally symmetric representative states. Since the collective $\textup{SU}(2)$ action commutes with particle permutations, the Hilbert space can be decomposed into sectors carrying irreducible representations of $\textup{SU}(2)$ and $S_{3}$, the permutation group of three particles, simultaneously. Thus, totally symmetric states are supported only on those $\mathrm{SU}(2)$ sectors that contain the irrep $(3)$ of $S_{3}$~\footnote{Here, $(3)$ denotes the partition associated with the totally symmetric one-dimensional (trivial) irreducible representation of $S_{3}$.}. In the decompositions below, boxed terms indicate the $\mathrm{SU}(2)$ irreducible subspaces belonging to this symmetry sector. For three qubits, this gives
\begin{equation}
    (\mathcal{H}_{1/2})^{\otimes 3}
    \simeq
    \boxed{\mathcal{H}_{3/2}}\oplus \mathcal{H}_{1/2}\oplus \mathcal{H}_{1/2}\, ,
\end{equation}
so that the symmetric sector is identified with the spin-$3/2$ irrep. For three qutrits, the corresponding $\mathrm{SU}(2)$-decomposition is
\begin{equation}
    (\mathcal{H}_{1})^{\otimes 3}
    \simeq
    \boxed{\mathcal{H}_{3}}\oplus 
    \mathcal{H}_{2}\oplus \mathcal{H}_{2}\oplus \boxed{\mathcal{H}_{1}}\oplus \mathcal{H}_{1}\oplus \mathcal{H}_{1}\oplus \mathcal{H}_{0}.
\end{equation}
Only one of the three spin-$1$ copies is totally symmetric under particle permutations; the other two have mixed permutation symmetry. The totally symmetric sector therefore decomposes as $\operatorname{Sym}^{3}(\mathcal{H}_{1})
\simeq \mathcal{H}_{3}\oplus\mathcal{H}_{1}$,
corresponding to the boxed terms~\cite{chryssomalakos2021symmetric}.

Other vertices common to all $\mathcal{R}^{(3,n)}$ are
\begin{equation}
    e_{1}
    =
    \left(1,\tfrac{1}{n},\tfrac{1}{n}\right)
    \, ,
    \quad
    e_{2}
    =
    \left(\tfrac{1}{n},1,\tfrac{1}{n}\right)
    \, ,
    \quad
    e_{3}
    =
    (\tfrac{1}{n},\tfrac{1}{n},1)
    \, .
    \label{e123def}
\end{equation}
They are  related by permutations and are connected to the separable vertex $e_{4}$ by corresponding segments $\ell_i$.
The states mapped on these segments correspond to the three biseparable partitions $1|23$, $2|13$, and $3|12$, respectively. Their characterization follows a similar reasoning to that of the totally symmetric states, with the relevant permutation group now being the $S_{2}$ subgroup associated with the two-particle subsystem. In particular, for the partition $1|23$, the exchange symmetry of particles $2$ and $3$ is resolved by the irrep subspaces of the $23$ subsystem. The corresponding classifications for the other two bipartitions follow by permutation symmetry.

Finally, the segments connecting each $e_{i}$ to $e_{0}$ admit a simple bipartite interpretation. For instance, $e_{1}$ corresponds to a $1|23$ bipartition in which subsystem $23$ is maximally entangled, while subsystem $1$ is separable from it. Moving along the segment toward $e_{0}$, the entanglement between $1$ and $23$ increases until it reaches its maximum at $e_0$.

For three parties of equal local dimension $n\geq2$, minimizing the averaged fidelity reduces to comparing its value at the five purity vectors $e_{0},\ldots,e_{4}$ introduced above. Indeed, the global state is pure and therefore has zero linear entropy $ S_L(\rho)=1-\Tr(\rho^{2})=0$, while complementary reductions have equal purities and therefore $ S_L(\rho_{\{a\}})=1-\Tr(\rho_{\{a\}}^{2})=1-\Tr(\rho_{\{b,c\}}^{2})=S_L(\rho_{\{b,c\}})$. Subadditivity of the linear entropy~\cite{audenaert2007subadditivity} then gives $1-p_a\leq(1-p_b)+(1-p_c)$, or equivalently $p_b+p_c-p_a\leq1$, for every permutation $(a,b,c)$ of $(1,2,3)$. Together with $1/n\leq p_a\leq1$, these inequalities define a polytope with precisely these five vertices. Since all five are physically attainable, it holds that
\begin{equation}
\operatorname{conv}\mathcal R^{(3,n)}
=\operatorname{conv}\{
e_{0},e_{1},e_{2},e_{3},e_{4}\}.
\label{eq:tripartite_convex_hull}
\end{equation}
The average fidelity in Eq.~(\ref{eq:f_bar_2}) is affine in the purities, so an optimal probe can always be chosen among the states represented by the five vertices: a generalized GHZ state at $e_0$, a maximally entangled pair tensored with a pure state of subsystem $a$ at $e_a$ ($a=1,2,3$), or a fully product state at $e_4$. Thus, the minimum is determined by these five vertices for every local dimension $n$, although the purity locus is generally nonconvex and degeneracies can lead to additional optimal probes (See the 3-qutrit case Section \ref{SubSec.3qutrit}).
\subsection{3 qubits}	
For three qubits, the full purity locus admits an explicit description, allowing us to identify the extended sets of optimal probes arising from degeneracies. After tracing over $\rho$ twice, say in spaces $a$ and $b$, one obtains a
$2\times2$ matrix of trace 1, so that, for $a,b,c$ all distinct,
	\begin{equation}
	\rho_{(c)}
    \equiv 
    \rho_{\{a,b\}}
	=
	\textup{diag}\bigl(\lambda^{(c)},1-\lambda^{(c)}\bigr)
    \, ,
	\end{equation}
where the values $\lambda^{(c)}\in[0,\tfrac{1}{2}]$ satisfy the triangle inequalities~\cite{hig:03}
	\begin{equation}
		\label{eq:const_lambda}
		\lambda^{(a)}
		\leq 
		\lambda^{(b)}+\lambda^{(c)}\, .
	\end{equation}	
The locus of points $\lambda = (\lambda^{(1)}, \lambda^{(2)}, \lambda^{(3)})$ is a triangular bipyramid contained in the cube $[0,\frac{1}{2}]^{3}$. The vertices of its base are given by the three biseparable states defined by $\lambda^{(a)}=\lambda^{(b)} = \tfrac{1}{2}$ and $\lambda^{(c)} = 0$, while its apexes correspond to the maximally entangled state $(\lambda^{(1)} = \lambda^{(2)} = \lambda^{(3)} = \tfrac{1}{2})$ and the separable state $(\lambda^{(1)} = \lambda^{(2)} = \lambda^{(3)} = 0)$. This geometric locus of the $\lambda$ values has appeared in Ref.~\cite{luna2024geometric}, where related entanglement measures for three-qubit systems were proposed.

In terms of $\lambda^{(a)}$, $p_{a}=\snm{\rho_{\{b,c\}}}=2(\tfrac{1}{2}-\lambda^{(a)})^{2}+\frac{1}{2}$, and the triangle inequalities in Eq.~(\ref{eq:const_lambda}) translate into
	\begin{equation}
		\left|\sqrt{2p_{a}-1}-\sqrt{2p_{b}-1}-\sqrt{2p_{c}-1}\right|\leq 1
        \, .
	\end{equation}
Within the purity cube $[1/2,1]^3$, the upper bound on the expression inside the absolute value is automatically satisfied, because the first square root is bounded above by $1$, while the other two are non-negative. The lower bound, however, imposes a nontrivial constraint, defining the region $\mathcal{R}^{(3,2)}$, which is invariant under permutations of the axes. 

\begin{figure}[hbt]
	    \centering
	    \includegraphics[width=0.75\linewidth]{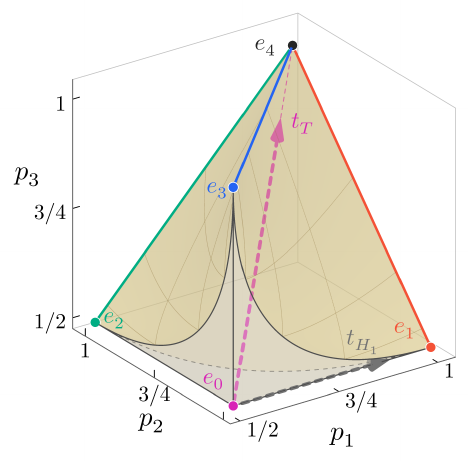}
	    \caption{Three-qubit purity locus $\mathcal{R}^{(3,2)}$. The black vertex $e_4$ represents fully separable pure states. The red, green, and blue edges joining $e_4$ to $e_1$, $e_2$, and $e_3$, respectively, represent biseparable pure states: one qubit factorizes from the remaining pair, whose entanglement increases along each edge from zero at $e_4$ to maximal at the colored endpoint. The magenta vertex $e_0$ represents pure states with all three one-qubit marginals maximally mixed. The magenta and gray (dashed) vectors represent the directions of $t_{T}$ (Toffoli gate) and $t_{H_1}$ (Hadamard gate acting on the first qubit), respectively --- their actual length is not relevant to the optimization problem. For ease of visualization, the $t$ vectors have been displaced parallel to themselves so that they emanate from $e_0$.}
    \label{fig:Had3_3qub}
	\end{figure}

Eq.~(\ref{eq:tripartite_convex_hull}) implies that at least one of the five vertices $e_0,\ldots,e_4$ is optimal for every transformation $Q$. Degeneracies may yield additional optimal probes along edges or over entire flat faces of the purity locus, as illustrated in Fig.~\ref{fig:Had3_3qub}. The interiors of the three curved boundary patches lie strictly inside the convex hull and therefore cannot be optimal for $t_Q\neq0$. They become optimal only for equisensed transformations, with $t_Q=0$, for which all pure probes are equally sensitive (see Sec.~\ref{sec:equi}).

We illustrate these results with two representative unitary gates. First, consider $Q=H_{a}$, the Hadamard gate $H=\frac{1}{\sqrt{2}}(\begin{smallmatrix} 1&1\\1&-1\end{smallmatrix})$ acting on qubit $a$ (identity in the rest). The optimal sensors form the flat face opposite the edge corresponding to biseparable states entangled in the remaining subsystems $b$ and $c$. They satisfy $\rho_a=I/2$ and hence maximize entanglement across the bipartition $a|bc$. The Coffman--Kundu--Wootters monogamy relation~\cite{coffman2000distributed},
$C_{ab}^{2}+C_{ac}^{2}+\tau_3
=2[1-\mathrm{Tr}(\rho_a^2)]=1$, where $C_{ab}$ and $C_{ac}$ denote the concurrences between the corresponding pairs, shows that optimality fixes the total entanglement across $a|bc$, while allowing different distributions between pairwise entanglement and the residual three-tangle $\tau_3$. Since the averaged fidelity depends only on this total, all pure probes with $\rho_a=I/2$ are equally optimal; their purity vectors fill the entire flat face. In Fig.~\ref{fig:Had3_3qub}, we choose $a=1$, the optimal sensors then map to the flat face with vertices $\{e_0,e_2,e_3\}$.

Second, consider the Toffoli gate $Q=T$, which flips the target qubit when both controls are in state $|1\rangle$. Since $\overline F_{[\rho]}(T)=29/54+(p_a+p_b+p_c)/27$, optimality requires all three one-qubit marginals to be maximally mixed, selecting the GHZ LU orbit represented by $e_0$,
independently of which qubit is chosen as the target and which two serve as controls (see Fig.~\ref{fig:Had3_3qub}). Thus, while Hadamard fixes one local purity and admits an optimal face, Toffoli fixes all three and selects a single vertex.

We note in passing that the $W$ state is optimal only for transformations satisfying $t_Q=0$, since its LU orbit maps to an interior point of the purity locus. These transformations we refer to as equisensed transformations and will be discussed in more detail in the next section.
    
Finally, we revisit rotations $R_{\eta}=e^{-i \eta J_{z}}$ and squeezing $Q_{\mu}=e^{-i \mu J_{z}^{2}}$, now in the context of three qubits. It is interesting to note that $t_{Q_{\mu}}=0$, \ie, the function $\bar{F}_{[\rho]}(Q_{\mu})$ is constant over the set of all pure tripartite qubits, whereas $t_{R_{\eta}}$ lies entirely along the diagonal,
    \begin{equation}
    t_{R_{\eta}}
    =
    \displaystyle \frac{2}{9\sqrt{3}}\sin^{2} 
    \left(\frac{\eta}{2}\right) 
    (5 \cos (\eta )+\cos (2 \eta)+3) \hat{e}_0
    \, .
    \end{equation}
In the interval $\eta\in(0,\frac{2\pi}{3})$, $t_{R_{\eta}}$ is in the same direction as $\hat{e}_0$; therefore, in this range the optimal sensor is the maximally entangled state (magenta vertex). On the other hand, in the interval $\eta\in(\frac{2\pi}{3},\pi]$, $t_{R_{\eta}}$ reverses direction, and, hence, the optimal sensor is the separable state.
\subsection{3 qutrits}
\label{SubSec.3qutrit}
For three qutrits, the minimum of the average fidelity is still determined by comparing its values at the five vertices in Eq.~(\ref{eq:tripartite_convex_hull}) (with $n=3$). We now characterize the full locus of physically admissible purity vectors, which, together with Eq.~(\ref{eq:f_bar_2}), describes the averaged sensing response of arbitrary pure probes and identifies all optimal purity vectors. For a pure three-qutrit state $\rho$, consider each subsystem $a\in\{1,2,3\}$ in turn, and let $b,c$ denote the other two. The reduced state of subsystem $a$ is obtained by tracing out $b$ and $c$. In its eigenbasis,
\begin{equation}
\rho_{\{b,c\}}
=\mathrm{Tr}_{b,c}(\rho)
=\mathrm{diag}\bigl(
\lambda^{(a)}_1,\lambda^{(a)}_2,\lambda^{(a)}_3
\bigr),
\end{equation}
where $0\leq\lambda^{(a)}_1\leq\lambda^{(a)}_2\leq\lambda^{(a)}_3$ and $\sum_{i=1}^3\lambda^{(a)}_i=1$. In contrast to the qubit case, each marginal spectrum is specified by two independent parameters. For each subsystem $a$, we choose
\begin{equation}
u^{(a)}=\lambda^{(a)}_1+\lambda^{(a)}_2,
\qquad
w^{(a)}=\lambda^{(a)}_2-\lambda^{(a)}_1.
\end{equation}
Thus, $u^{(a)}$ determines the largest eigenvalue through $\lambda_3^{(a)}=1-u^{(a)}$, while $w^{(a)}$ specifies the splitting between the two smaller eigenvalues:
\begin{equation}
\lambda^{(a)}_1=\frac{u^{(a)}-w^{(a)}}{2},
\quad
\lambda^{(a)}_2=\frac{u^{(a)}+w^{(a)}}{2}.
\end{equation}

The three reduced-density-matrix spectra are not independent, but must be compatible with a common pure three-qutrit state. In the $u$ variables introduced above, spectral positivity and ordering, together with Higuchi's compatibility conditions~\cite{hig:03one}, are equivalent to the constraints $u^{(a)}\leq u^{(b)}+u^{(c)}$ for $u^{(a)}\in[0,\frac{2}{3}]$, imposed for every permutation $(a,b,c)$ of $(1,2,3)$. Regarding the variables $w$, we find:
\begin{equation}
\label{eq:new_inequalities_u}
0\leq w^{(a)}\leq 1-H^{abc}\, 
,\qquad 
|w^{(a)}-w^{(c)}|\leq W^{abc},
\end{equation}
where
\begin{equation}
\begin{aligned}
H^{abc}
=
\max\Bigl\{&
u^{(a)}+|2u^{(a)}-1|,\\
&\frac12\bigl|3(u^{(c)}-u^{(b)})
+w^{(b)}-w^{(c)}\bigr|
\Bigr\}\, ,\\
\\
W^{abc}=\min\Bigl\{&
2u^{(b)}+u^{(a)}-u^{(c)},\,
\frac{3u^{(b)}+w^{(b)}}{2},\\
&3(u^{(b)}+u^{(c)}-u^{(a)})+w^{(b)}
\Bigr\}.
\end{aligned}
\end{equation}

We denote by $\Omega\subset\mathbb R^6$ the set of points $(u,w)$, with $u=(u^{(1)},u^{(2)},u^{(3)})$ and $w=(w^{(1)},w^{(2)},w^{(3)})$, satisfying $0\leq u^{(a)}\leq2/3$, $u^{(a)}\leq u^{(b)}+u^{(c)}$, and Eq.~(\ref{eq:new_inequalities_u}), for every permutation $(a,b,c)$ of $(1,2,3)$. Thus, $\Omega$ is a convex polytope parametrizing exactly the triples of reduced one-qutrit spectra compatible with a pure three-qutrit state~\cite{hig:03one}.

\begin{figure*}[hbt]
	    \centering
	    \includegraphics[width=.92\linewidth]{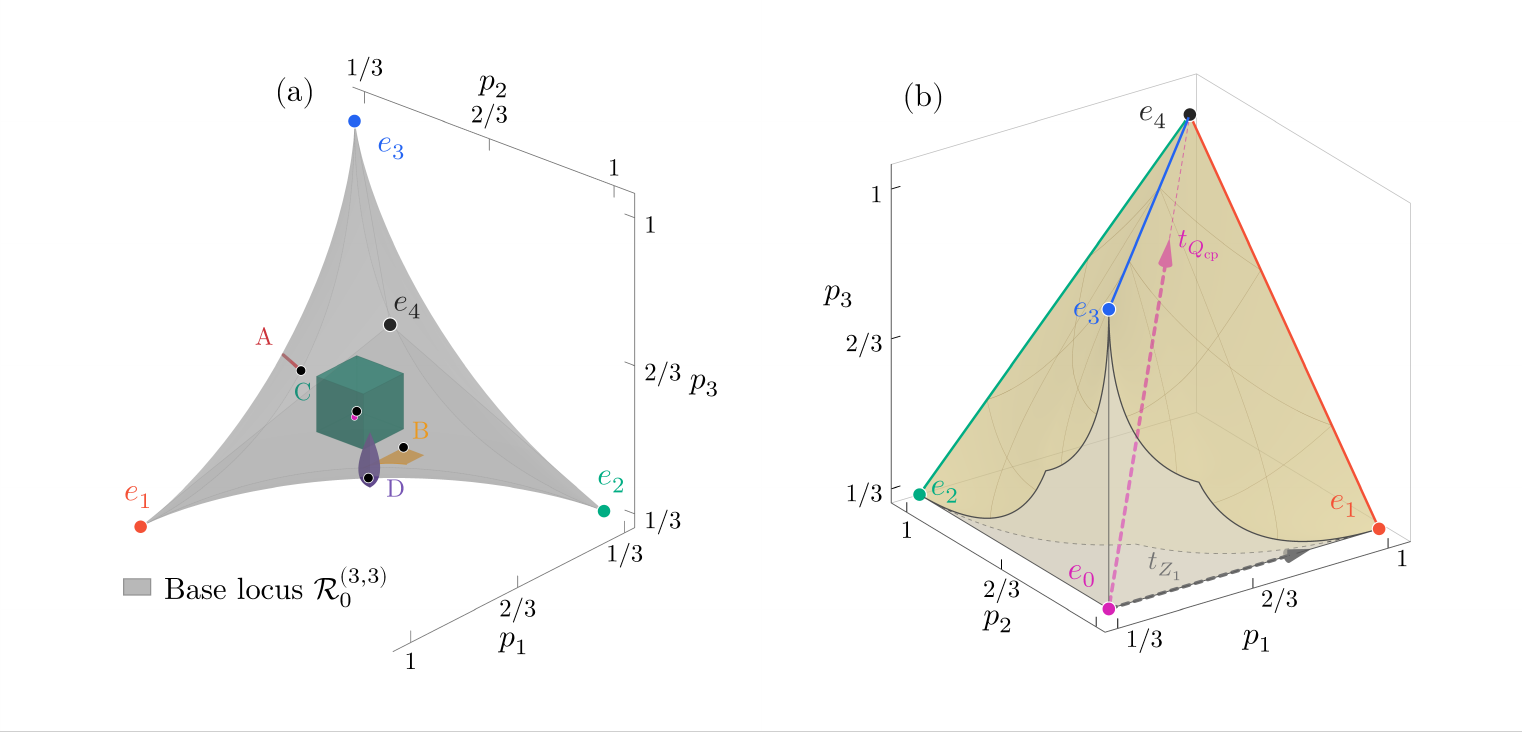}
	    \caption{(a) The $\tilde{p}$-locus $\mathcal{R}_0^{(3,3)}$, which already includes the five vertices $e_\mu$ in (\ref{e04def}), (\ref{e123def}), with four chosen points $A$, $B$, $C$, $D$ and the corresponding blobs $h_{A,B,C,D}$ with dimensions ranging from 1 to 3. (b) The $p$-locus $\mathcal{R}^{(3,3)}$, obtained as the union of all blobs over $\mathcal{R}_0^{(3,3)}$. $\mathcal{R}^{(3,3)}$ includes strictly $\mathcal{R}_0^{(3,3)}$, but their convex hulls coincide. \rema{The magenta and grey (dashed) vectors represent the directions of $t_{Q_{\mathrm{cp}}}$ (controlled phase flip transformation) and $t_{Z_1}$ (phase gate applied to qudit $1$), respectively}.}
    \label{fig:tpf}
	\end{figure*}

The single-particle purities $p_{a} = \sum_{i} (\lambda_{i}^{(a)})^{2}$ can be expressed as $p_{a}=\tilde{p}_{a}+q_{a}$, where $\tilde{p}_{a}$ and $q_{a}$ are given by
\begin{equation}
    \tilde{p}_{a}
    =
    \displaystyle\frac{3}{2}\left[u^{(a)}-\displaystyle\frac{2}{3}\right]^{2}+\displaystyle\frac{1}{3}\, ,\quad 
    q_{a}
    =
    \displaystyle\frac{1}{2}(w^{(a)})^{2}\, .
\end{equation}
As a consequence, the locus $\mathcal{R}^{(3,3)}$ can be described as follows. Let $\mathcal{R}^{(3,3)}_{0}$ denote the locus of points $\tilde{p}\equiv (\tilde{p}_{1},\tilde{p}_{2},\tilde{p}_{3})$ that satisfy the triangle inequalities (see Fig.~\ref{fig:tpf}-a),
\rema{\begin{equation}
\sqrt{3\tilde{p}_{a}-1}+\sqrt{3\tilde{p}_{b}-1}-\sqrt{3\tilde{p}_{c}-1}
\leq
\sqrt{2}
\, .
\end{equation}}
For a fixed $\tilde{p}\in\mathcal{R}^{(3,3)}_{0}$, the allowed values of $q(w)=(q_{1},q_{2},q_{3})$ are determined by the points $(u(\tilde{p}),w)$ that belong to $\Omega$. We therefore associate with each $\tilde{p}$ the ``blob''
\begin{equation}
    h_{\tilde{p}}
    =
    \Bigl\{\tilde{p}+q(w): (u(\tilde{p}),w)\in \Omega\Bigr\}
    \, .
\end{equation}
The locus $\mathcal{R}^{(3,3)}$ of the purities is then 
obtained as the union of these blobs (see Fig.~\ref{fig:tpf}-b),
\begin{equation}
    \mathcal{R}^{(3,3)}=\bigcup_{\tilde{p}\in \mathcal{R}^{(3,3)}_{0}}h_{\tilde{p}}\, .
\end{equation}
\rema{For three qutrits, Eq.~(\ref{eq:single_party_unitary}) is illustrated by the phase gate $Z_a$, which applies $V=\mathrm{diag}(1,e^{2\pi i/3},e^{4\pi i/3})$ to qudit $a$ and the identity on the other two}. Its average fidelity is $\bar F_{[\rho]}(Z_a)=(3p_a-1)/8$. All pure probes with $p_a=1/3$ attain the zero minimum. These include the vertices $e_{0}$, $e_{b}$, and $e_{c}$, illustrating how genuinely tripartite and biseparable probes can be equally effective.

The three-qutrit controlled phase flip transformation, $Q_{\mathrm{cp}}=I-2\ket{222}\bra{222}$~\cite{muthukrishnan2000multivalued}, probes all three local purities equally
$\bar F_{[\rho]}(Q_{\mathrm{cp}})=(185+p_a+p_b+p_c)/216$. Minimizing this response requires all three marginals to be maximally mixed, selecting the single purity vector $e_{0}$ and giving $\bar F_{\min}=31/36$. A single optimal vertex, however, need not imply a single entanglement structure. Both the generalized GHZ state, $|\mathrm{GHZ}_3\rangle=\frac{1}{\sqrt{3}}(|000\rangle+|111\rangle+|222\rangle)$,
and the totally antisymmetric state
$|A_3\rangle=\frac{1}{\sqrt{6}}(|012\rangle+|120\rangle+|201\rangle-|021\rangle-|102\rangle-|210\rangle)$, map to this vertex despite belonging to distinct LU orbits.
\section{Equisensed transformations}
\label{sec:equi}
Let us consider the unitary transformations $Q$ equisensed by every $k$-partite state. They are characterized by $t_{Q}=0$, which is a necessary and sufficient condition for  $\bar{F}_{[\rho]}(Q)$ to be independent of $\rho$:
\begin{eqnarray}
\label{eq:vec_tau_zero}
t_{Q}
=
0
\quad 
\Longleftrightarrow
\quad
\bar{F}_{[\rho]}(Q)
=
\tau_{Q} \text{ for all } \rho
\, .
\end{eqnarray}
From an experimental perspective, equisensed transformations identify a particularly simple class of processes: after local randomization, their response is completely independent of the probe state. This is relevant whenever local reference frames are uncontrolled, unavailable, or deliberately removed, as in randomized-measurement and twirling-based protocols. The condition $t_{Q}=0$ therefore provides an exact criterion for when probe engineering, including multipartite entanglement, cannot affect the averaged sensing response. Conversely, $t_{Q} \neq 0$ signals a dependence of the average fidelity on the probe, so that different LU orbits can be distinguished by the protocol.

Condition~(\ref{eq:vec_tau_zero}) can be reinterpreted in terms of the partial traces of $Q$ using definition~(\ref{eq:sep_t_tau}) as
\begin{equation}
\label{eq:null_Q_purity}
\begin{array}{ll}
\displaystyle\frac{\snm{Q_{X(2^{k-1}+i)}}
+
\snm{Q_{\overline{X(2^{k-1}+i)}}}}{n^{1+|\overline{X(i)}|}
\bigl(
1+n^{k-2(1+|\overline{X(i)}|)}
\bigr)
}
=
\displaystyle\frac{
|\Tr(Q)|^{2}
+
n^{k}
}{
1+n^{k}
}
\, ,
\end{array}
\end{equation}
where $|\overline{X(i)}|$, following definition~(\ref{eq:X_symbol}) of $X(i)$, denotes the number of 1's in the word $\sigma(i-1)$. For further details, see Appendix~\ref{ap:insensitive}.

Now consider the following structure in (\ref{eq:null_Q_purity}): let $i$ be an index such that
\[
|X(2^{k-1}+i)|
=
a\, ,\qquad
|\overline{X(2^{k-1}+i)}|
=
k-a,
\]
so that the left-hand side of (\ref{eq:null_Q_purity}) exhibits an $a|k-a$ bipartition in the sum of a purity of $Q$ traced over $a$ subsystems and a purity of $Q$ traced over $k-a$ subsystems-- for example, $i=1$ always generates a $1|k-1$ bipartition in the l.h.s., $\snm{Q_{\{1\}}}+\snm{Q_{\{2,\dots,k\}}}$.

All indices generating an $a|k-a$ bipartition have the same r.h.s. Indeed, the dependence on $i$ in the r.h.s. appears via~\footnote{Note that $\sigma(2^{k-1}+q-1)=1\tilde{\sigma}(q-1)$, where $\tilde{\sigma}(q-1)$ is the word of length $k-1$, \ie, adding $2^{k-1}$ to $q-1$ simply appends a 1 as the first bit.}
\[|\overline{X(i)}|
=
|\overline{X(2^{k-1}+i)}|-1
=
k-a-1\, .
\]
Specifically, define $I_{k}^{(a)}$ as the set of all subsets of $I_{k}$ with cardinality $a$,
\begin{eqnarray}
    I_{k}^{(a)}
    =
    \bigl\{X\subset I_{k}:\,|X|=a\bigr\}\, ,
\end{eqnarray}
then, for every $X\in I_{k}^{(a)}$, one has
\begin{equation}
\displaystyle\frac{\snm{Q_{X}}+\snm{Q_{\overline{X}}}}{n^{a}+n^{k-a}}
=   \displaystyle\frac{n^{k}+|\Tr(Q)|^{2}}{1+n^{k}}\, .
\label{eq:part_q}
\end{equation}

As a particular case, let us consider LU transformations, \ie, those of the form 
\begin{equation}
Q
=
U_{1}\otimes U_{2}\otimes\dots\otimes U_{k}
\, ,
\label{QU1Uk}
\end{equation}
for which Eq.~(\ref{eq:part_q}) allows a complete characterization of equisensed transformations for any number $k$ of qudits. The case $k=2$ has already been analyzed in detail in Sec.~\ref{sec:bipartite_case}. For $k\geq 3$, there are two disjoint families of equisensed transformations, a one-parameter family given by
\begin{eqnarray}
    \label{eq:fam_1}
    Q
    =
    e^{i\phi} I^{\otimes k}
    =
    e^{i\phi} I\, ,\qquad \phi\in[0,2\pi)\, ,
\end{eqnarray}
and another family satisfying
\begin{eqnarray}
    \label{eq:fam_2}
    |\Tr(U_{1})|
    =
    |\Tr(U_{2})|
    =
    \ldots
    =
    |\Tr(U_{k})|
    =
    1\, .
\end{eqnarray}
More details about the above can be found in App.~\ref{ap:insensitive}.

Regarding the $Q$-family characterized by~(\ref{eq:fam_2}), 
the condition $|\Tr(U)|=1$ on a unitary matrix $U$ is quite restrictive for low values of its dimension $n$: putting $\tau \equiv \Tr(U)$ we get, for $n=2$, that the eigenvalues of $U$ must be of the form $\lambda_{\pm}=e^{\pm i \pi/3} \tau$, so that $U^3=-\tau^3 I$.
In terms of rotations, $U$ describes (up to a phase) a qubit rotation by an angle of $2\pi/3$. 

For $n=3$, divide the eigenvalues by $\tau$, giving phase factors $a$, $b$, $c$, with $a+b+c=1$. Taking the complex conjugate of this relation and multiplying by $abc$ results in $ab+bc+ca=abc$, from which $(1-a)(1-b)(1-c)=0$ follows. Thus, one of $a$, $b$, $c$ is equal to 1, and the other two then sum to zero, which means that the trace $\tau$ itself is an eigenvalue, and the other two differ in sign. 
It is easy to see that if $U$ represents a rotation (in the respective spin-1 $\mathrm{SU}(2)-$irrep for qutrits), the rotation angle can only be $\pi/2$ or $\pi$. 
However, a generic unitary transformation $U$ with $|\Tr(U)|=1$ is not a rotation. An example is the matrix 
\begin{equation}
    \label{Un3}
    U=
    \left(
    \begin{array}{ccc}
    0 & -1 & 0
    \\
    1 & 0 & 0
    \\
    0 & 0 & 1
    \end{array}
    \right)
    \, ,
\end{equation}
with eigenvalues $\{1,\, i, \, -i\}$. One way to verify that this transformation is not a rotation is to consider the qutrit as a spin-1 system and employ the Majorana representation (for details on the Majorana representation of spin states see, e.g.,~\cite{Chr.Guz.Ser:18}). In the standard $S_z$ eigenbasis, this matrix maps the state $\ket{s,m}=\ket{1,1}$, with Majorana constellation given by two coincident stars at the north pole, onto $\ket{1,0}$, which has antipodal stars at the north and south poles, which shows that the two states cannot be connected by a rotation.

For general qudits, assuming that $U$ represents a rotation by an angle $\eta$, with eigenvalues (up to a common phase factor) 
$e^{-im\eta}$, $m=0, \ldots ,n-1$, 
one gets 
\begin{equation}
    \label{trUn}
    |\Tr(U)|=\left| \chi_n(\eta) \right|
    \, ,
\end{equation}
with $\chi_n(\eta)$ defined in~(\ref{eq:char_s_irrep}).
Squaring the right hand side of~(\ref{eq:char_s_irrep}) and setting it equal to 1 gives $\cos(n\eta)=\cos\eta$. Using the identity $\cos\eta-\cos(n\eta)=2\sin((n+1)\eta/2)\sin((n-1)\eta/2)$, the allowed values of $\eta$ can be inferred,
\begin{equation}
    \eta=\frac{2m\pi}{n-1} 
    \, ,
    \quad
    \text{or}
    \quad
    \eta=\frac{2m\pi}{n+1} 
    \, ,
    \quad
    m \in \mathbb{Z}
    \, ,
    \quad
    0 < \eta \leq \pi
    \, .
\end{equation}
When $U$ represents a more general transformation writing its eigenvalues in the form $e^{i\phi_a}$, $a=1,\ldots,n$, the constraint $|\Tr(U)|=1$ results in
\begin{equation}
    \label{phiab}
    \sum_{a>b=1}^n \cos(\phi_a-\phi_b)=\frac{1-n}{2}
    \, ,
\end{equation}
which defines the locus of admissible eigenvalues in the torus $T^n$ parametrized by the $\phi_a$'s. Note that 
\begin{enumerate}[label=(\roman*)]
\item
The above relation, which involves only phase differences, is clearly invariant under multiplication of $U$ by a phase factor (so that one can take, say, $\phi_1=0$) --- note that it fixes the average cosine, over all pairs of eigenvalues, to the value $-1/n$. The $\arccos$ of the average $\cos$ is then greater than $\pi/2$, which means that the eigenvalues cannot cluster close to each other.
\item 
The fact that the trace of $U$ is a phase factor means that the above locus is that of oriented equilateral (unit-sided) $(n+1)$-gons in the complex plane (with a vertex fixed at the origin and allowing for self-intersections and coincident vertices), a space that has been studied extensively in robotics: for $n$ even it is a smooth, compact, orientable hypersurface of dimension $n-1$ inside $T^n$; for $n=2m+1$ odd it is of the same dimension $n-1$ but it has $\binom{n}{m}$ circles of conical singularities (for details see~\cite{MilgramTrinkle2004}). The same polygon space describes the zero-magnetization ground-state
configurations of $n+1$ classical planar unit spins with equal antiferromagnetic pairwise couplings~\cite{FarberFromm2011}.
The constraint $|\Tr(U)|=1$ also characterizes those fixed-spectrum ensembles $\{V^\dagger UV\}$, with $V$ Haar-distributed in $\mathrm{U}(n)$, that form a unitary $1$-design, connecting this geometry to isospectral twirling~\cite{Oliviero2021isospectral}.
\item 
For every point in the locus above, the eigenvectors of $U$ may still be chosen at will. Constructing an equisensed LU transformation $Q$ amounts to repeating this procedure for each factor $U_i$ in the right hand side of~(\ref{QU1Uk}).
\end{enumerate}
\section{Conclusions}
\label{sec:Conclusions}

In this work, we have developed a geometric framework for identifying optimal pure multipartite probes of arbitrary finite unitary transformations, using the fidelity averaged over LU realizations as the sensing criterion. The average response is an affine function of the reduced-state purities, separating the properties of the probe from those of the transformation. This reduces probe optimization to the minimization of a linear functional over a transformation-independent locus of physically admissible purity vectors. In particular, states with identical reduced purities have the same averaged response, even when they belong to distinct LU orbits.

For bipartite systems of arbitrary identical local dimension, this construction gives a complete classification: the optimal probes are either separable or maximally entangled, unless all pure probes are equally sensitive. Entanglement may therefore either improve or degrade detection performance, depending on the transformation. 

For tripartite systems of arbitrary identical local dimension, the optimization reduces to comparing the values of the average fidelity at the five vertices of the convex hull of the purity locus. An optimal probe can therefore always be chosen as a generalized GHZ state, a maximally entangled state of two parties tensored with a pure state of the third, or a fully product state, although degeneracies may yield additional optimal probes for special transformations. The three-qutrit examples reveal a further degeneracy: distinct entanglement classes, such as those of the generalized GHZ and totally antisymmetric states, can share the same purity vector and therefore exhibit the same average response to every transformation.

We have also obtained a general criterion for equisensed transformations and classified the families of LU transformations whose average response is independent of the probe state, regardless of its entanglement.

Our framework also connects with parameter estimation: for infinitesimal transformations generated by a fixed Hamiltonian, minimizing the average fidelity is equivalent, to leading order in the transformation parameter, to maximizing the quantum Fisher information averaged over the LU orbit. This connection highlights the broader applicability of the geometric approach, which also underlies the treatment of quantum channels and entanglement shift developed in the companion article~\cite{related_paper_2}.

\section*{Acknowledgments}
Financial support is acknowledged, in the form of a SECIHTI (Mexico) postdoctoral fellowship (LFAM), a SECIHTI SNI assistantship (AGFD) and the SECIHTI CBF-2025-I-676 and DGAPA-PAPIIT-UNAM IN112224 projects (LFAM, CC, AGFD). JM and ESE acknowledge the FWO and the F.R.S.-FNRS for their funding as part of the Excellence of Science program (EOS project 40007526).
\vspace{1cm}
\appendix
\section{The \texorpdfstring{$\tilde{r}$}{Lg}-vector representation} 
\label{Ap:r_vector} 

Starting from Eq.~(\ref{PrhoQ2}) and the identification of $\mathbb{B}$ in Eq.~(\ref{eq:mat_B}), we can express $\bar{F}_{[\rho]}(Q)$ directly as
\begin{equation}
	\label{eq:PrhoQ_2_ap}
	\bar{F}_{[\rho]}(Q)
	=
	\bra{\boldsymbol{Q}'}\Lambda^{\otimes k} \ket{\boldsymbol{\rho}'}
    \, ,
\end{equation}	
where, for any $A\in M_{n^{k}}(\mathbb{C})$, the symbols
\begin{equation}
	\boldsymbol{A}
	=
	A^{\dagger}\otimes A\, ,\qquad \Pi\ket{\boldsymbol{A}}
	=
	\ket{\boldsymbol{A}'}\, 
	\label{boldSymbol}
\end{equation}
are defined. Regarding $\Lambda^{\otimes k}$, in order to work only with squared norms of partial traces and not linear combinations of them, is convenient not to use directly the orthonormal basis, but the $\{\mathcal{E}_i\}$ basis. In this way, using the expression in Eq.~(\ref{Lambdadef}) and the transformation $M$ introduced in Eq.~(\ref{eq:transf_matrix_M}), we obtain the $k$-partite extension given by
\begin{equation}
	\label{eq:proj_Lambda_2}
	\Lambda^{\otimes k}
	=
\displaystyle\sum\limits_{i,j,l=1}^{2^{k}}	(M^{\otimes k})_{i,j}\ket{e_{\sigma(j-1)}}\bra{e_{\sigma(l-1)}}	(M^{\otimes k})_{i,l}\, ,
\end{equation}
where $\ket{e_{\sigma(i-1)}}$ is defined by
\begin{equation}
	\label{eq:e_sigma}
\ket{e_{\sigma(i-1)}} 
=
\bigotimes_{j=1}^{k}\ket{\mathcal{E}_{\sigma(i-1)_{j}}}\ ,
\end{equation}
where $\sigma(q)_{j}$ is the $j$-th digit in the $k$-binary-string $\sigma(q)$. 

Now, given the projections $\braket{\mathcal{E}_{0}|j_{x},k_{x},i_{x},l_{x}}=\delta_{i_{x},j_{x}}\delta_{k_{x},l_{x}}$ and $\braket{\mathcal{E}_{1}|j_{y},k_{y},i_{y},l_{y}}=\delta_{k_{y},i_{y}}\delta_{j_{y},l_{y}}$, it follows that the projections of $\ket{\boldsymbol{A}'}$ onto $\ket{e_{\sigma(i-1)}}$ are given by the quantities $(\tilde{r}_{A})_{i}=\snm{A_{X(i)}}$ defined in Eq.~(\ref{eq:purities_vec}). Indeed, taking $x\in X(i)$ and $y\in \overline{X(i)}$,
\[\begin{array}{ll}
	\braket{e_{\sigma}|\boldsymbol{A}'}
	&=
	\overline{A}^{IJ}A^{KL}
	\prod\limits_{x}\braket{I|j_{x},k_{x},i_{x},l_{x}}\prod\limits_{y}\braket{F|j_{y},k_{y},i_{y},l_{y}}\\
	\\
	&=
	\prod\limits_{y}\delta_{k_{y},i_{y}}\delta_{j_{y},l_{y}}\Bigl(\overline{A}^{IJ}\prod\limits_{x}\delta_{i_{x},j_{x}}\Bigr)\Bigl(A^{KL} \prod\limits_{x}\delta_{k_{x},l_{x}}\Bigr)\\
	\\
	&=
	\Tr(A_{X(i)}^{\dagger}A_{X(i)})
	=
	(\tilde{r}_{A})_{i}\, .
\end{array}\]
In this sense, informally, each identity appearing in $\ket{e_{\sigma(i-1)}}$ performs a partial trace on both $A^{\dagger}$ and $A$, while the remaining swap operators $F$ simply mix the reduced matrices $A^{\dagger}_{X(i)}$ and $A_{X(i)}$ through the trace.

Now, returning to Eq.~(\ref{eq:PrhoQ_2_ap}), we find exactly the expression in Eq.~(\ref{eq:PrhoQ_2_b}), 
\[\begin{array}{ll}
\bar{F}_{[\rho]}(Q)
&=
\displaystyle\sum\limits_{i,j,l}^{2^k} (M^{\otimes k})_{i,j} (M^{\otimes k})_{i,l}\braket{\boldsymbol{Q}'|e_{\sigma(j-1)}}\braket{e_{\sigma(l-1)}|\boldsymbol{\rho}'}\\
\\
&=
\displaystyle\sum\limits_{i,j,l=1}^{2^k}(M^{\otimes k})_{i,j}(M^{\otimes k})_{i,l} (\tilde{r}_{Q})_{j}(\tilde{r}_{\rho})_{l}
=
G(\tilde{r}_{Q},\tilde{r}_{\rho})\, ,
\end{array}\]
where we identify the metric (\ref{eq:metric_G}) as
\begin{equation}
\label{eq:metric_G_2}
G
=
(M^{\otimes k})^{T}(M^{\otimes k})\, .
\end{equation}

\section{Equisensed transformations}
\label{ap:insensitive}
To find (\ref{eq:null_Q_purity}), we write
\begin{eqnarray}
\label{eq:G_plus_block}
G_{+}
=
\left(\begin{array}{cc}
A&b\\
b^{T}&c
\end{array}\right)\, ,
\end{eqnarray}
where $A$ is the principal $N\times N$ submatrix, together with the decomposition
\begin{equation}
\tilde{r}_{Q}^{+}
=
\tilde{r}_{Q}^{+(N)}
\oplus
(\tilde{r}_{Q}^{+})_{N+1}\, .
\end{equation}
Eq.~(\ref{eq:vec_tau_zero}) then yields $\tilde{r}^{+(N)}_{Q}=-(\tilde{r}_{Q}^{+})_{N+1}A^{-1}b$. Equivalently, using the block decomposition
\[
G_{+}^{-1}
=
\left(\begin{array}{cc}
E&f\\
f^{T}&g
\end{array}\right)\, ,
\]
and the identity $Af+gb=0$, which follows from $G_{+}G_{+}^{-1}=I$, one obtains
\begin{equation}
\tilde{r}^{+(N)}_{Q}
=
(\tilde{r}^{+}_{Q})_{N+1}\frac{f}{g}\, .
\end{equation}

The components of $G_{+}^{-1}$ are
\begin{equation}
(G_{+}^{-1})^{\alpha\beta}
=
n^{k}
\bigl(
n^{s_{\alpha,\beta}}
+
n^{k-s_{\alpha,\beta}}
\bigr)\, ,
\end{equation}
which implies
\begin{equation}
\label{eq:null_Q}
(\tilde{r}_{Q}^{+(N)})_{i}
=
\frac{
n^{1+|\overline{X(i)}|}
\bigl(
1+n^{k-2(1+|\overline{X(i)}|)}
\bigr)
}{1+n^{k}}
(\tilde{r}_{Q}^{+})_{N+1}\, .
\end{equation}
Rewriting this condition in terms of the squared Hilbert–Schmidt norm of a partial trace of $Q$ gives exactly~(\ref{eq:null_Q_purity}).

We now turn to the characterization of equisensed LU families for $k\geq 3$ --the case $k=2$ is described in Sec.\ref{sec:bipartite_case}-- for which we have the following proposition:
\begin{proposition}
   For $k\geq 3$, every LU equisensed transformation satisfies the condition
   \begin{eqnarray}
       |\Tr(U_{1})|
       =
       |\Tr(U_{2})|
       =
       ...
       =
       |\Tr(U_{k})|
       =
       n \sqrt{u}\, ,
       \label{eq:prop_1}
   \end{eqnarray}
    for $u\in\{1,1/n^{2}\}$.
\end{proposition}
To prove this proposition, let us begin by defining the variables $(u_{1},\dots,u_{k})\in[0,1]^{k}$ and the function $P$ --with condition $P(\emptyset)\equiv 1$-- through
\begin{eqnarray}
    u_{i}
    =
    \left(\displaystyle\frac{|\Tr(U_{i})|}{n}\right)^{2}
    \, ,
    \qquad
    P(X)
    =
    \prod_{j\in X} u_{j}
    \, ,
\end{eqnarray}
in terms of which the conditions (\ref{eq:part_q}) can be written, for every $X \in I_{k}^{(a)}$, as
\begin{equation}
P(X)+\displaystyle\frac{P(\overline{X})}{n^{2a-k}}
=
(1+n^{k-2a})\left(\displaystyle\frac{1+n^{k}P(I_{k})}{
1+n^{k}}\right)\, .
\label{eq:P_a}
\end{equation}
Observe that, for every $j\in X$ and $j\notin Y$, one has
    \begin{equation}
    \label{eq:pP_1}
    P(X)=u_j P(X \backslash\{j\}), \quad P(\bar{Y})=u_j P(\overline{Y \cup\{j\}}),
\end{equation}

We start with the case $k\geq 3$. For any pair of indices $i,j\in I_{k}$, consider $Z\subset I_{k}-\{i,j\}$ with $|Z|=a-1$, so that $Z_{i}\equiv Z\cup\{i\}$ and $Z_{j} \equiv Z\cup\{j\}\in I_{k}^{(a)}$. Using (\ref{eq:pP_1}), the equality $P(Z_{i})+n^{k-2a}P(\overline{Z_{i}})
=
P(Z_{j})+n^{k-2a}P(\overline{Z_{j}})$ leads to the constraints
\begin{equation}
(u_{i}-u_{j})\Bigl(P(Z)-n^{k-2a}P\bigl(\overline{Z\cup\{i,j\}}\bigr)\Bigr)
=
0\, .
\end{equation}
These constraints enforce $u_{1}=u_{2}=...=u_{k}$, \ie, condition (\ref{eq:prop_1}). Indeed, suppose that for some pair $(i,j)$ one has $u_{i}\neq u_{j}$. Then 
\begin{equation}
P(Z)
=
n^{k-2a} P\bigl(\overline{Z\cup\{i,j\}}\bigr)\, .
\end{equation}
For simplicity, let us take $i=1$ and $j=2$. For $a=1$, since $|Z|=0$, we only have the case $Z=\emptyset$, which yields
\begin{equation}
n^{k-2}P(\overline{\{1,2\}})
=
1\, .
\label{eq:P12}
\end{equation}
For $a=2$, $|Z|=1$, and therefore $Z=\{m\}$ for every $m\in I_{k}-\{1,2\}$, so that
\begin{equation}
u_{m}
=
n^{k-4}P\bigl(\overline{\{1,2,m\}}\bigr)\, .
\label{eq:P12m}
\end{equation}
Dividing (\ref{eq:P12m}) by (\ref{eq:P12}) yields the condition $u_{m}=n^{-1}$, valid for every $m\in I_{k}-\{1,2\}$,
\[
u_{m}
=
\displaystyle\frac{n^{k-4}P\bigl(\overline{\{1,2,m\}}\bigr)}{n^{k-2}P\bigl(\overline{\{1,2\}}\bigr)}
=
\displaystyle\frac{1}{n^{2} u_{m}}
\, 
\quad
\Longrightarrow
\quad
u_{m}
=
\displaystyle\frac{1}{n}
\, .
\]
However, these values are compatible only for $n=1$. Indeed, taking $X=\{m\}$ in (\ref{eq:P_a}) with $u_{m}=\frac{1}{n}$ yields the condition $(n^{k-1}-1)(n-1)=0$, whose only real positive solution is $1$. We may therefore conclude that necessarily $u_{1}=u_{2}$, \ie, all $u$'s must take the same value. With this in mind, (\ref{eq:P_a}) can be rewritten as
\begin{equation}
    \displaystyle\frac{u^{a}\left(1+n^{k-2a}u^{k-2a}\right)}{1+n^{k-2a}}
    =
    \displaystyle\frac{1+n^{k}u^{k}}{1+n^{k}}\, .
    \label{eq:prop_2}
\end{equation}
To find the solutions $u$ of (\ref{eq:prop_2}), introduce the variable $\zeta=n\,u$ and define
\begin{eqnarray}
    W_{a}(\zeta)
    =
    \displaystyle\frac{1}{n^{a}}\left(\displaystyle\frac{\zeta^{a}+\zeta^{k-a}}{1+\zeta^{k}}\right)\, .
\end{eqnarray}
Then (\ref{eq:prop_2}) is equivalent to
\begin{eqnarray}
    W_{a}(\zeta)
    =
    \displaystyle\frac{1+n^{k-2a}}{1+n^{k}}
    \equiv
    w\, .
    \label{eq:W_a}
\end{eqnarray}
To solve (\ref{eq:W_a}), note that $W_{a}$ has an extremum at $\zeta=1$, specifically a global maximum on the interval $[0,n]$. Indeed, $W_{a}$ is invariant under the inversion $\zeta\rightarrow \zeta^{-1}$, and therefore $W'_{a}(\zeta)=-\zeta^{-2} W'_{a}(\zeta^{-1})$. Evaluating at $\zeta=1$ immediately yields $W'_{a}(1)=0$. On the other hand, a direct computation gives
\small
\[\begin{array}{ll}
W'_{a}(\zeta)
&=
\displaystyle\frac{\zeta^{a-1}\Bigl[a(1+\zeta^{k})(1-\zeta^{k-2a})+k\zeta^{k-2a} (1-\zeta^{2a})\Bigr]}{n^{a}(1+\zeta^{k})^{2}}\, ,
\end{array}
\]\normalsize
from which it follows that $W_{a}'(\zeta)>0$ for $0\leq \zeta <1$. Hence---by inversion symmetry---$W_{a}'(\zeta)<0$ for $1<\zeta \leq n$. Furthermore, two solutions of (\ref{eq:W_a}) are $\zeta=n$ and $\zeta=1/n$. Since $\frac{1}{n}<1<n$, it follows that $W_{a}(\zeta)>w$ for every $\zeta\in(\frac{1}{n},n)$, whereas $W_{a}(\zeta)<w$ for every $\zeta\in [0,\frac{1}{n})$. Therefore, the only solutions of (\ref{eq:W_a}) are $\zeta=\frac{1}{n}$ and $\zeta=n$. Equivalently, in terms of $u$, the only solutions of (\ref{eq:prop_2}) are $u=1/n^{2}$ and $u=1$.


\bibliographystyle{apsrev4-2}
\bibliography{Refs}
\end{document}